\pdfoutput=1
\documentclass[12pt,a4paper]{article}
\usepackage[margin=25mm]{geometry}
\usepackage[numbers,sort&compress,super]{natbib}
\usepackage{natmove}
\makeatletter\let\nmv@natbib@detect\relax\makeatother
\usepackage[T1]{fontenc}
\usepackage{lmodern}
\usepackage{amsmath,amssymb,bm}
\IfFileExists{mhchem.sty}{\usepackage[version=4]{mhchem}}{\def\usechemfallback{1}}
\ExplSyntaxOn
\ifdefined\usechemfallback
\NewDocumentCommand{\ce}{m}{
  \group_begin:
  \tl_set:Nn \l_tmpa_tl {#1}
  \regex_replace_all:nnN { ([0-9]+) } { _{\1} } \l_tmpa_tl
  \ensuremath{\mathrm{\tl_use:N \l_tmpa_tl}}
  \group_end:
}
\fi
\ExplSyntaxOff

\usepackage{booktabs,longtable,tabularx,array}
\usepackage{graphicx,xcolor}
\usepackage{placeins}
\usepackage{hyperref}
\usepackage{xurl}
\usepackage{microtype}
\hypersetup{colorlinks=true,citecolor=blue,linkcolor=blue,urlcolor=blue}
\newcommand{\dd}{\mathrm{d}}
\newcommand{\fund}{\mathrm{fund}}
\newcommand{\dir}{\mathrm{dir}}
\newcommand{\cell}{\mathrm{cell}}
\newcommand{\Gbar}{\overline{G}}
\newcommand{\gcond}{\langle g_{\parallel}\rangle_{\mathrm{\Delta}}}
\newcommand{\Jbar}{\overline{J}}
\usepackage{subcaption}

\author{Binbin Liu$^{1,*}$ and Nicola Marzari$^{1,2,3}$\\[0.8em]
\begin{minipage}{0.92\linewidth}\centering\small\itshape
$^{1}$Theory and Simulation of Materials (THEOS), and National Centre for Computational Design and Discovery of Novel Materials (MARVEL), \'Ecole Polytechnique F\'ed\'erale de Lausanne, CH-1015 Lausanne, Switzerland\\[0.3em]
$^{2}$Laboratory for Materials Simulations (LMS), Paul Scherrer Institut, CH-5232 Villigen PSI, Switzerland\\[0.3em]
$^{3}$Theory of Condensed Matter, Cavendish Laboratory, University of Cambridge, Cambridge CB3 0US, United Kingdom\\[0.3em]
\upshape $^{*}$Corresponding author: binbin.liu@epfl.ch
\end{minipage}}
\date{}
\title{Quantum-metric-driven search for bright excitons in two-dimensional semiconductors}

\begin{document}
\microtypesetup{activate=false}
\addtocontents{toc}{\protect\setcounter{tocdepth}{-1}}
\maketitle
\begin{abstract}

Optically bright monolayers have been sought since the discovery of strong emission from two-dimensional \ce{MoS2}. However, $GW$--Bethe--Salpeter calculations are too costly for high-throughput screening. Here we show that the oscillator strength of an exciton is bounded by the quantum metric of its interband transitions, and that the band-edge quantum metric, an independent-particle quantity, ranks exciton brightness. From 2702 monolayers in the Materials Cloud 2D database, we shortlist 55 dynamically stable ones with direct or quasi-direct gaps and compute their sheet conductance and quantum metric from Wannier Hamiltonians with spin--orbit coupling. $GW$--Bethe--Salpeter calculations for 23 monolayers show that the thermally accessible exciton weight follows the quantum metric of a 0.1-eV window above the direct gap, whereas wider windows and the sheet conductance rank it less well. We identify two-dimensional semiconductors beyond the transition-metal dichalcogenides with excitons comparable to or brighter than those of \ce{MoS2} and link the exciton oscillator strength to the independent-particle quantum metric.

\end{abstract}

\section{Introduction}
The strong photoluminescence of the monolayer transition-metal dichalcogenide (TMD) \ce{MoS2} arises from strongly bound excitons and from a direct band gap. The indirect semiconducting gap of the bulk turns into a direct band gap in the monolayer, which makes \ce{MoS2} a promising candidate for optoelectronics.\cite{Mak2010,Splendiani2010} In monolayer \ce{WSe2}, the direct gap allows electrically driven light emission without phonon assistance, as needed for light-emitting diodes.\cite{Ross2014NN} Searching for efficient monolayer light emitters beyond the TMDs remains an open problem.

A direct fundamental gap is the usual first criterion, as the electrons and holes recombine without the help of a phonon.
But it does not guarantee a bright optical edge, which is determined by the optical transition matrix elements and the emergent many-body excitons due to the reduced dielectric screening in two dimensions (2D).
First-principles calculations on the optical matrix elements find large variations in band-edge coupling among direct-gap materials,\cite{Xu2024DUV,GomezBastidas2025} where a direct gap can be dark when the edge transition is forbidden, as in \ce{Cu2O}\cite{Elliott1961Cu2O} and wurtzite \ce{GaP}.\cite{daSilva2020WzGaP}
An indirect-gap semiconductor can also absorb and emit through its minimum direct transition when this lies only a few $k_BT$ above the fundamental gap, making it thermally accessible for carriers. However, such quasi-direct materials are normally excluded from the start of the high-throughput screening.\cite{Xu2024DUV,Wang2024DirectGap,Dinic2024,GomezBastidas2025}

For 2D semiconductors, the deciding quantity is the oscillator strength of the low-energy excitons, which are normally bound by hundreds of meV below the quasiparticle band gap and carry most of the edge optical response.\cite{Wang2018RMP} The $GW$--Bethe--Salpeter equation ($GW$-BSE) describes the exciton behavior. However, it is too costly to solve for a large set of materials. Therefore calculating the optical conductance at the independent-particle (IP) level is a practical and less expensive way to approach the problem.

The optical absorption of an atomically thin material is described by the optical sheet conductance.\cite{Matthes2016} At the IP level, it sums the vertical transitions at a given photon energy, each weighted by its squared dipole transition matrix element. The optical sheet conductance has a geometric interpretation, because the squared dipole is the interband quantum metric (QM), which is the real part of the quantum geometric tensor, whose imaginary part gives the celebrated Berry curvature.\cite{ProvostVallee1980,Marzari1997,Ahn2022,OnishiFu2024,Ghosh2024QuantumGeometryOptical,Yu2025QuantumGeometry,Kang2025QGT,LiLiu2026}
The QM interpretation of the optical absorption
holds also for interacting electrons\cite{Souza2000,OnishiFu2025}
and the QM bounds the measurable dielectric constant of an insulator.\cite{OnishiFu2025,Komissarov2024}
For excitons, which are interacting electron--hole pairs, the role of the quantum metric has been studied in topological model systems\cite{QiuWu2025} and organic semiconductors.\cite{Jankowski2025,Thompson2025ExcitonTransport} In real inorganic 2D materials, it is not yet understood whether and how the quantum metric correlates with the exciton oscillator strength and with the brightness of the thermally accessible excitons, which are essential for light emission.

Here we show, through theoretical derivations combined with first-principles high-throughput calculations, that the quantum metric of the IP band edge bounds and ranks the exciton brightness, by which we mean the weight of the thermally accessible excitons. The transition dipole of an exciton is a coherent sum of the interband Berry connections whose squares form the QM, so its weight is bounded by the QM of the transitions it is built from (Figure~\ref{fig:concept}). Screening the 2702 monolayers of the Materials Cloud 2D database (MC2D),\cite{Mounet2018,Campi2023}  we shortlist 55 dynamically stable monolayers with direct or quasi-direct gaps beyond the TMDs (Figure~\ref{fig:discovery}). $GW$-BSE calculations with spin--orbit coupling for 22 of them and for \ce{MoS2} show that the QM averaged over a 0.1-eV window, $\approx 4 k_BT$ at 300~K, above the minimum direct gap ranks the thermally accessible exciton weight (Spearman $\rho=0.90$), whereas the IP sheet conductance has little predictive power. Among the monolayers with the largest band-edge quantum metric, \ce{ZrNCl}, \ce{HfBrN}, and \ce{PbTe} have bright excitons in the visible range, comparable to or stronger than those of \ce{MoS2}, and \ce{TiNCl}, \ce{Tl2O}, \ce{La2GeI2}, and \ce{KCdAs} in the infrared.

\section{Results}
\subsection{Quantum metric and the bound on the exciton weight}
\label{sec:geometry}
\label{sec:bound}
\begin{figure}[tbp]
\centering
\includegraphics[width=\linewidth]{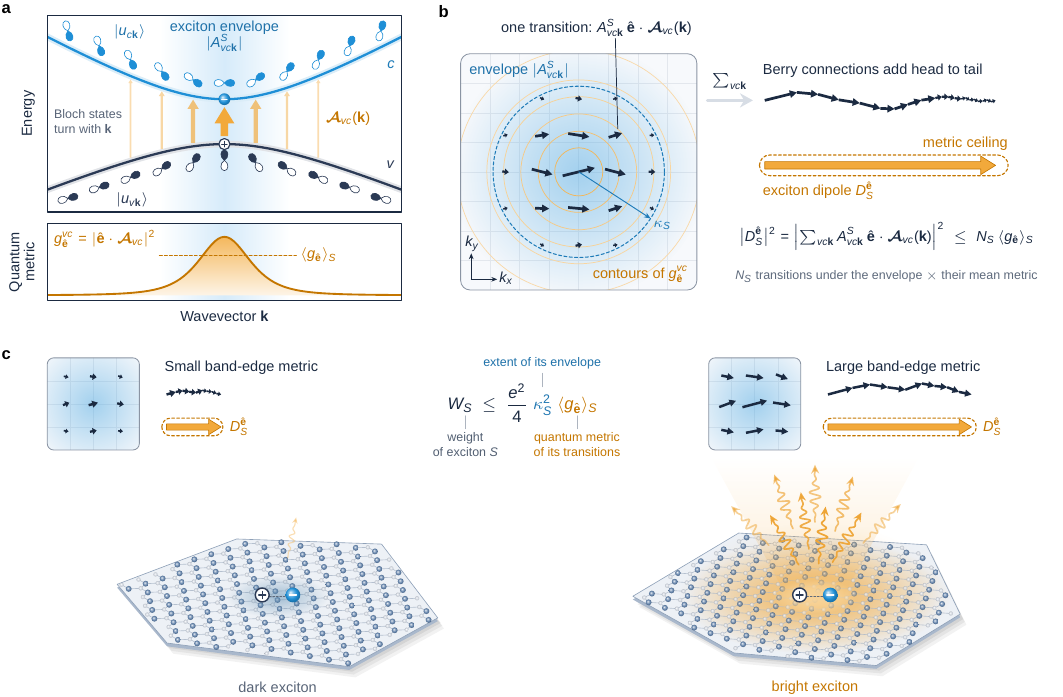}
\caption{\textbf{Quantum-metric bound on the exciton weight.}
\textbf{a} Valence ($v$) and conduction ($c$) bands of a two-band model. The Bloch states evolve as $\mathbf k$ changes, and the interband Berry connection $\boldsymbol{\mathcal A}_{vc}(\mathbf k)$ measures how fast they evolve. Its squared projection is the quantum metric plotted in the lower panel. An exciton is built from the transitions under its envelope $|A^S_{vc\mathbf k}|$ (blue shading), and the dashed line is their mean metric $\langle g_{\hat{\mathbf e}}\rangle_S$.
\textbf{b} Coherent sum of the transitions under the envelope in the $k_x$--$k_y$ plane. Each arrow is the contribution $A^S_{vc\mathbf k}\,\hat{\mathbf e}\cdot\boldsymbol{\mathcal A}_{vc}(\mathbf k)$ of one transition, and the dashed circle of radius $\kappa_S$ encloses the $N_S$ transitions that the envelope occupies. Placed head to tail, the arrows add up to the transition dipole $D_S^{\hat{\mathbf e}}$ of the exciton (orange arrow). The dipole cannot be longer than $\sqrt{N_S\langle g_{\hat{\mathbf e}}\rangle_S}$ (dashed outline).
\textbf{c} Two monolayers with bright and dark excitons. With a small band-edge metric the dipole is short and the exciton is dark (left); with a large band-edge metric the dipole is long and the exciton is bright (right). The inequality in the middle is the bound of Equation~\eqref{eq:wbound} on the exciton weight $W_S$, which is proportional to $|D_S^{\hat{\mathbf e}}|^2$.}
\label{fig:concept}
\end{figure}

We begin with the optical sheet conductance at the IP level.
The sheet-conductance tensor is defined as $\mathbf G(E)=L_\perp\boldsymbol\sigma(E)$, which is the volume-normalized conductivity multiplied by the height $L_\perp=\Omega_{\rm cell}/A_{\rm cell}$, with $\Omega_{\rm cell}$ the volume of the cell and $A_{\rm cell}$ the area of the in-plane cell.\cite{Matthes2016}
The real part of the sheet conductance for an in-plane unit polarization $\hat{\mathbf e}$ is
\begin{equation}
\operatorname{Re}G_{\hat{\mathbf e}}(E)
=
\frac{\pi e^2}{\hbar N_kA_{\rm cell}}
\sum_{\mathbf kvc}(f_v-f_c)\,
\Delta_{cv}(\mathbf k)
\left|\hat{\mathbf e}\cdot\boldsymbol{\mathcal A}_{vc}(\mathbf k)\right|^2
\delta\!\left[E-\Delta_{cv}(\mathbf k)\right],
\label{eq:sheet_conductance_intro}
\end{equation}
where the sum runs over the $N_k$ sampled wavevectors, the valence bands $v$, and the conduction bands $c$; $f_n$ is the band occupation, $\Delta_{cv}(\mathbf k)=\varepsilon_{c\mathbf k}-\varepsilon_{v\mathbf k}$ the vertical transition energy, and $\boldsymbol{\mathcal A}_{vc}(\mathbf k)=i\langle u_{v\mathbf k}|\nabla_{\mathbf k}u_{c\mathbf k}\rangle$ the interband Berry connection between cell-periodic Bloch spinor wavefunctions $u_{\mathbf k}$.
Each transition enters with its energy difference $\Delta_{cv}$ times the quantum metric of the transition (Figure~\ref{fig:concept}a),\cite{Ahn2022,OnishiFu2024}
\begin{equation}
g_{\hat{\mathbf{e}}}^{vc}(\mathbf{k})
=
\left|\hat{\mathbf{e}}\cdot\boldsymbol{\mathcal{A}}_{vc}(\mathbf{k})\right|^{2},
\label{eq:transition_quantum_metric}
\end{equation}
which has units of length squared.
The quantum metric is a clean and gauge-invariant measure of the interband transition that requires no further rescaling of the energies.

We separate the optical sheet conductance into a joint-density-of-states (JDOS) part and a quantum metric part. Putting $\Delta_{cv}=E$ on the energy shell and using the definition of the quantum metric, we obtain
\begin{align}
\operatorname{Re}G_{\hat{\mathbf e}}(E)&=\frac{\pi e^2}{\hbar}\,E\,J(E)\,\langle g_{\hat{\mathbf e}}\rangle_E,
\end{align}
with $J(E)=(N_kA_\cell)^{-1}\sum_{\mathbf kvc}(f_v-f_c)\,\delta[E-\Delta_{cv}(\mathbf k)]$ (per unit area and energy), and the QM averaged over all the available transitions at $E$, $\langle g_{\hat{\mathbf e}}\rangle_E=\sum_{\mathbf kvc}(f_v-f_c)\,g_{\hat{\mathbf e}}^{vc}\,\delta[E-\Delta_{cv}]\big/\sum_{\mathbf kvc}(f_v-f_c)\,\delta[E-\Delta_{cv}]$.

To measure the optical absorption near the band edge, we define the band-edge conductance by averaging over a window of width $\Delta$ above the minimum direct gap, $E_g^{\dir}=\min_{vc\mathbf k}\Delta_{cv}(\mathbf k)$, which is
\begin{align}
\Gbar_{\hat{\mathbf e},\Delta}&=\frac{1}{\Delta}\int_{E_g^{\dir}}^{E_g^{\dir}+\Delta}\operatorname{Re}G_{\hat{\mathbf e}}(E)\,\dd E
=\frac{\pi e^2}{\hbar}\,\overline{E}_\Delta\,\Jbar_{\Delta}\,\langle g_{\hat{\mathbf e}}\rangle_{\mathrm{\Delta}}.
\label{eq:windowg}
\end{align}
Here $\Jbar_{\Delta}=\Delta^{-1}\int J(E)\,\dd E$ (in eV$^{-1}$\,\AA$^{-2}$) is the number of transitions in the window per unit area and energy, $\langle g_{\hat{\mathbf e}}\rangle_{\mathrm{\Delta}}=\int J\langle g_{\hat{\mathbf e}}\rangle_E\,\dd E\big/\int J\,\dd E$ (in \AA$^2$) is the quantum metric averaged over transitions in the window, and $\overline E_\Delta$ is the metric-weighted mean energy, which lies between $E_g^{\dir}$ and $E_g^{\dir}+\Delta$ (see Supplementary Note~4 for details).
For monolayers we calculate the in-plane response along two directions. The polarization-averaged edge conductance is $\Gbar_\Delta=(\Gbar_{x,\Delta}+\Gbar_{y,\Delta})/2=(\pi e^2/2\hbar)\,\overline{E}_\Delta\,\Jbar_{\Delta}\,\gcond$, with $\gcond=\langle g_{xx}\rangle_{\mathrm{\Delta}}+\langle g_{yy}\rangle_{\mathrm{\Delta}}$, where a single in-plane direction $p$ enters through $\langle g_{pp}\rangle_{\mathrm{\Delta}}$.

The optical edge response of a monolayer semiconductor is usually dominated by its excitons, due to weak dielectric screening in 2D. To capture the excitonic effects, one has to go beyond the IP description above. We assign to each exciton level $S$ a weight $W_S$ in absolute units (eV\,\AA), defined as the area of its peak in the imaginary part of the sheet polarizability, $\operatorname{Im}\alpha_{2D}(E)=\sum_S W_S\,\delta(E-E_S)$ (Supplementary Note~10.1), which can be obtained from $GW$-BSE calculations.
The oscillator strength per unit area is $(2m_e/\pi e^2\hbar^2)\,E_SW_S$, with $m_e$ the electron mass.
We also introduce the thermally accessible exciton weight,
\begin{equation}
\langle W\rangle_T=\frac{\sum_S W_S\,e^{-(E_S-E_0)/k_BT}}{\sum_S g_S\,e^{-(E_S-E_0)/k_BT}},
\label{eq:wboltz}
\end{equation}
which is the Boltzmann average of the exciton weights, with $g_S$ the degeneracy of level $S$ and $E_0$ the lowest exciton energy. At room temperature, the exponential thermal weight concentrates on the excitons mostly within a 100-meV window above the lowest level.
With $T=300$~K, we define $\langle W\rangle_{300\,\mathrm K}$ as the exciton brightness.
In this work, we only consider
zero-momentum excitons in free-standing monolayers.
One can also define the weight of the strongest bound exciton below the $GW$ quasiparticle band gap, $W_{\rm sb}$, the quantity that an absorption measurement would normally pick up first.

The quantum metric enters the exciton weights $W_S$ as an upper bound. The exciton envelope function $A^S_{vc\mathbf k}$ is the Fourier transform of the wavefunction $\phi_S(\mathbf r)$ of the relative motion of the electron and the hole in real space, with $\mathbf r = \mathbf r_e - \mathbf r_h$.
At $\mathbf r = 0$, $\phi_S(0) \propto \sum_{\mathbf k} A^S_{\mathbf k}$, where
$|\phi_S(0)|^2$ is the probability density at zero distance between the electron and hole.
For an exciton $S$ with envelope function $A^S_{vc\mathbf k}$, one can define the transition dipole as $D_S^{\hat{\mathbf e}}=\sum_{vc\mathbf k}A^S_{vc\mathbf k}\,\hat{\mathbf e}\cdot\boldsymbol{\mathcal A}_{vc}(\mathbf k)$,\cite{RohlfingLouie2000} which is a coherent sum of the same interband Berry connections whose squares can be related to the QM (Figure~\ref{fig:concept}b). By the triangle and Cauchy--Schwarz inequalities, the exciton weight is bounded by the quantum metric of the transitions that build the exciton (Figure~\ref{fig:concept}c),
\begin{equation}
W_S=\frac{\pi e^2}{N_kA_{\rm cell}}\bigl|D_S^{\hat{\mathbf e}}\bigr|^2 \le\frac{e^2}{4}\,\kappa_S^2\,\langle g_{\hat{\mathbf e}}\rangle_S,
\label{eq:wbound}
\end{equation}
where $\kappa_S^2=4\pi\bigl(\sum_{vc\mathbf k}|A^S_{vc\mathbf k}|\bigr)^2/(N_kA_{\rm cell})$ measures the extent of the exciton envelope in the Brillouin zone and $\langle g_{\hat{\mathbf e}}\rangle_S=\sum_{vc\mathbf k}|A^S_{vc\mathbf k}|\,g^{vc}_{\hat{\mathbf e}}(\mathbf k)\big/\sum_{vc\mathbf k}|A^S_{vc\mathbf k}|$ is the quantum metric of the transitions weighted by the modulus of the envelope, with $\sum_{vc\mathbf k}|A^S_{vc\mathbf k}|^2=1$ (see Supplementary Note~10 for details).
Dividing by $(e^2/4)\,\kappa_S^2$, we obtain the bound for the effective quantum metric of an exciton,
\begin{equation}
g^{\rm eff}_S=\frac{W_S}{(e^2/4)\,\kappa_S^2}=\frac{\bigl|D_S^{\hat{\mathbf e}}\bigr|^2}{N_S}\le\langle g_{\hat{\mathbf e}}\rangle_S,
\label{eq:geff}
\end{equation}
with $N_S=\bigl(\sum_{vc\mathbf k}|A^S_{vc\mathbf k}|\bigr)^2$ the number of coherently occupied transitions.

Both sides now have the units of a quantum metric: $g^{\rm eff}_S$ is the metric that the exciton realizes after the coherent sum, and $\langle g_{\hat{\mathbf e}}\rangle_S$ is the available metric of all the transitions. Their ratio is the fraction of the bound that the exciton reaches. The $G_0W_0$ calculation shifts the energies but keeps the wavefunctions from density functional theory (DFT),\cite{Onida2002} so the exciton $\langle g_{\hat{\mathbf e}}\rangle_S$ is an average of the same $g^{vc}_{\hat{\mathbf e}}(\mathbf k)$ that enters the IP $\langle g_{\hat{\mathbf e}}\rangle_{\mathrm{\Delta}}$ of Equation~\eqref{eq:windowg}. Therefore, the quantum metric can be estimated at the IP level.

\subsection{Shortlisting 55 direct and quasi-direct monolayers}
\label{sec:screening}

\begin{figure}[tbp]
\centering
\includegraphics[width=0.95\linewidth]{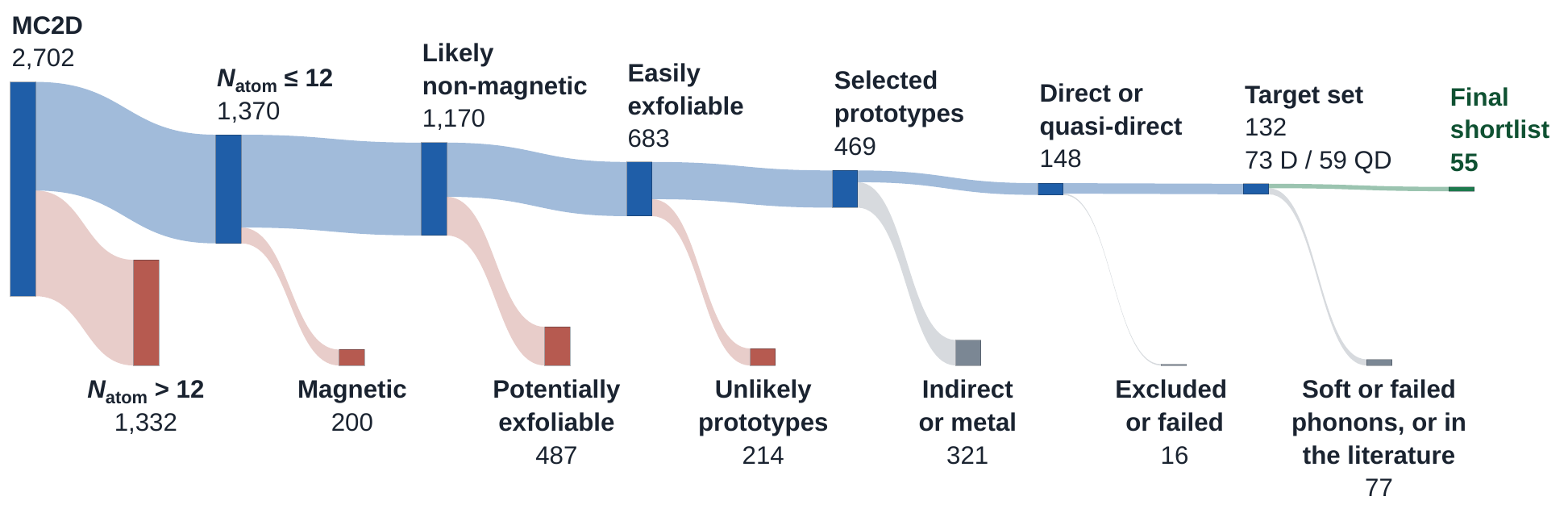}
\caption{\textbf{Screening of the 2702 monolayers of the Materials Cloud 2D database.} We shortlist 55 dynamically stable monolayers for the optical calculations. Red branches mark the general database-level filters, and gray branches mark the filters designed for screening potential optical candidates (see Supplementary Note~1 for explanation of all criteria).}
\label{fig:discovery}
\end{figure}

The 55 monolayers come from the 2702 relaxed structures of the MC2D. We apply four filters to screen on cell size, magnetism, exfoliability, and structural prototype, reducing the set to 469 candidates (Figure~\ref{fig:discovery}).
For a semiconductor we distinguish the fundamental gap $E_g^{\fund}=\min_{c\mathbf k}\varepsilon_{c\mathbf k}-\max_{v\mathbf k}\varepsilon_{v\mathbf k}$ from the minimum direct gap $E_g^{\dir}$ and call their difference $\Delta_{\dir}=E_g^{\dir}-E_g^{\fund}$ the directness offset.
We call a gap direct when $\Delta_{\dir}\leq1$~meV, quasi-direct when $1<\Delta_{\dir}\leq60$~meV, and indirect otherwise.
We calculate the scalar-relativistic bands and projected density of states of the 132 easily exfoliable non-magnetic structures with a direct or quasi-direct band gap and of their bulk parents. We then carry the 132 monolayers through the phonon calculations and shortlist 55 promising candidates for further optical screening (see Supplementary Note~1 for details).

\subsection{Independent-particle optical conductance at the band edge}
\label{sec:ip55}

We construct the Wannier Hamiltonians for the 55 monolayers including spin--orbit coupling (SOC).
Searching over the full Brillouin zone (BZ), we find that 35 of the 55 monolayers are direct, 17 are quasi-direct, and three become indirect (Supplementary Note~2).
We then calculate the optical sheet conductance with Equation~\eqref{eq:sheet_conductance_intro} and average it over a window of $\Delta=0.1$~eV, about $4k_BT$ at 300~K, which gives what we call the IP brightness of the band edge.
An edge is IP-dark when $\Gbar_\Delta<0.10~\mu$S, IP-weak when $0.10\leq\Gbar_\Delta<5~\mu$S, and IP-bright when $\Gbar_\Delta\geq5~\mu$S.
The set of 55 monolayers contains 40 IP-bright, eight IP-weak, and seven IP-dark edges.

We evaluate the two edge factors $\gcond$ and $\Jbar_{\Delta}$ for the 55 shortlisted monolayers.
Monolayer \ce{MoS2}, calculated with the same protocol as a reference, has $\Gbar_\Delta=62~\mu$S and would rank tenth. The brightest IP edges come from indirect \ce{La2GeI2} and the direct-gap oxide \ce{Tl2O} (235 and $217~\mu$S). The heptahalides \ce{Nb3SBr7}, \ce{Ta3TeI7}, and \ce{Ta3SeI7} from the \ce{M3PQ7} class follow (121, 111, and $108~\mu$S).
For the IP-dark materials, we get the direct-gap \ce{MgPS3}, \ce{AuBr}, \ce{InBrO}, and \ce{LaIO} with edge responses of 0.091, 0.051, 0.052, and $0.004~\mu$S,
and the direct-gap \ce{TeRhCl} is IP-weak ($0.74~\mu$S).
In Supplementary Data~1, we provide all the shortlisted materials with their calculated electronic, vibrational, and optical properties.

\begin{figure}[htbp]
  \centering
  \includegraphics[width=0.92\linewidth]{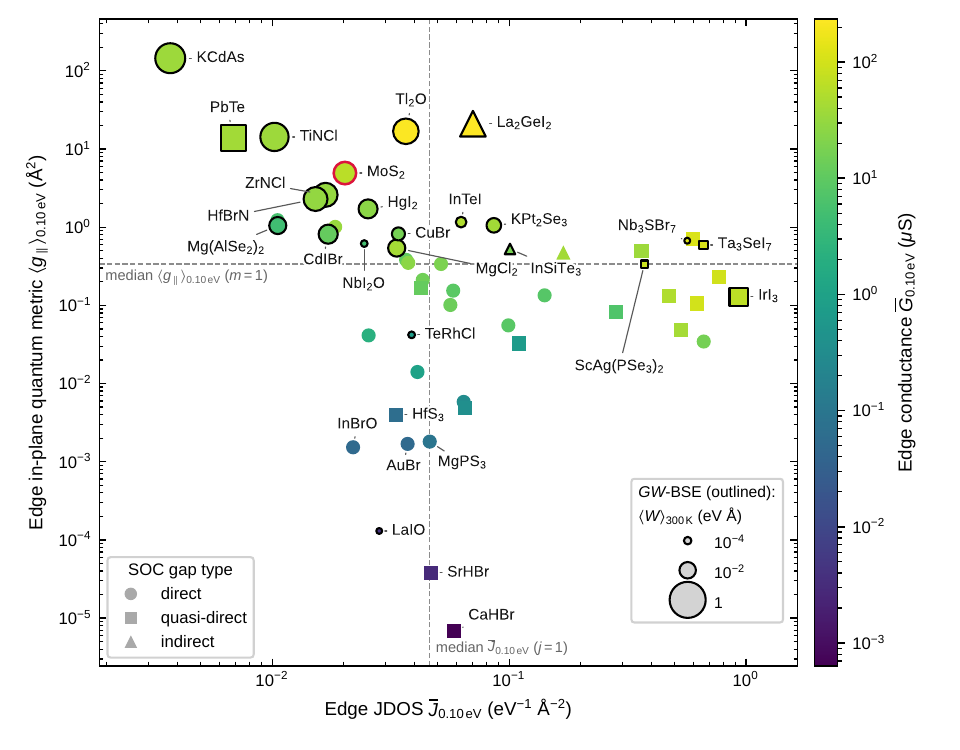}
  \caption{\textbf{Quantum metric and joint density of states (JDOS) at the band edge of the 55 monolayers.} Horizontal axis: edge JDOS $\Jbar_{\Delta}$; vertical axis: edge in-plane quantum metric $\gcond$ in Equation~\eqref{eq:windowg}; with $\Delta=0.1$~eV. The color gives the independent-particle edge conductance $\Gbar_\Delta$ in $\mu$S.
  The shape of the marker distinguishes direct, quasi-direct, and indirect gaps with spin--orbit coupling. Markers with a thick black outline are the 23 monolayers for which we performed $GW$--Bethe--Salpeter ($GW$-BSE) calculations; their size indicates the thermally accessible exciton weight $\langle W\rangle_{300\,\mathrm K}$ of Equation~\eqref{eq:wboltz} (also listed in Table~\ref{tab:bse_candidates}). The remaining markers, drawn at a common size, have no $GW$-BSE calculation.
  Dashed lines mark the set medians that normalize $j$ and $m$.
  The circle with the red outline is monolayer \ce{MoS2} (MC2D-204) for reference.
  }%
  \label{fig:geometry}
\end{figure}

The IP-bright edges arise in two ways: from a large QM or a large JDOS near the band edge. In Figure~\ref{fig:geometry}, we plot every material with respect to these two factors, normalized to the set medians, $j=\Jbar_{\Delta}/\operatorname{median}(\Jbar_{\Delta})$ and $m=\gcond/\operatorname{median}(\gcond)$, with medians of $0.0462$~eV$^{-1}$\,\AA$^{-2}$ and $0.338$~\AA$^2$.
\ce{Tl2O} has a quantum metric $50\times$ the median and is the brightest direct-gap material.
The quasi-direct \ce{Ta3SeI7} combines a 14-fold JDOS with an edge quantum metric less than twice the median, which places it fifth in the set. Large JDOS values come from nested, nearly dispersionless band edges, where the valence and conduction bands run parallel over long contours and the transition energy changes slowly with momentum (Supplementary Note~5).\cite{Carvalho2013}
The direct-gap selenide \ce{Mg(AlSe2)2} is the opposite case, with an above-median QM of $m=3.1$ but a below-median JDOS of $j=0.23$ that limits its IP brightness.
Across the set, $\gcond$ spans more than seven orders of magnitude between the darkest and the brightest edge, while the JDOS spans only about two. Therefore, according to Equation~\eqref{eq:windowg},
the QM is the decisive factor for the IP brightness, which is less affected by the JDOS.

We plot the distribution of the quantum metric over the Brillouin zone in Supplementary Data~1.
At the bright edges, the QM of the band-edge transitions is largest at the point $\mathbf k_0$ of the minimum direct gap, and the 0.1-eV window is usually a small pocket around it.
At dark edges such as \ce{LaIO}, \ce{AuBr}, and \ce{InBrO} the metric vanishes at $\mathbf k_0$ and grows away from it.

\subsection{Correlation between exciton weights and quantum metric}
\label{sec:excitons}

\begin{figure}[tbp]
\centering
\includegraphics[width=0.98\linewidth]{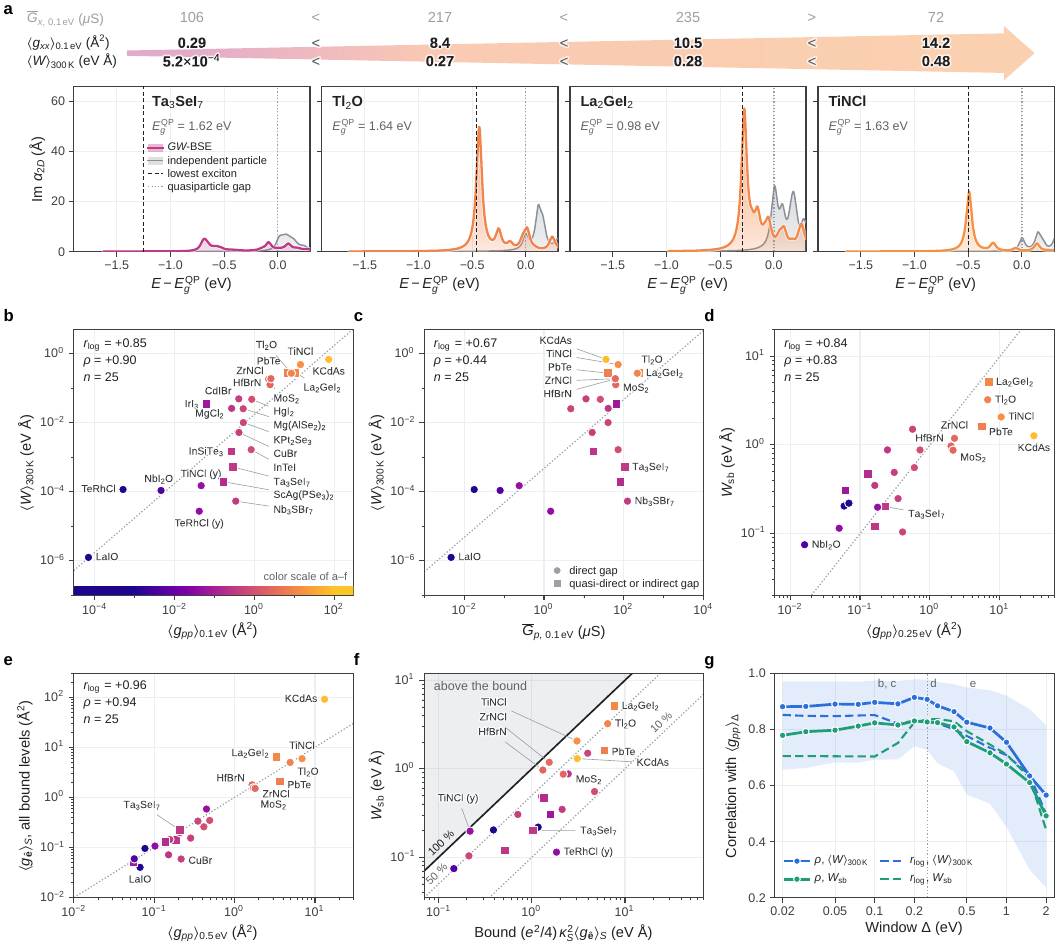}
\caption{\textbf{$GW$--Bethe--Salpeter ($GW$-BSE) exciton weights against the independent-particle (IP) quantum metric.}
\textbf{a} IP (gray) and $GW$-BSE (colored) sheet polarizability $\operatorname{Im}\alpha_{2D}$ for a field along $x$, relative to the quasiparticle direct gap, for \ce{Ta3SeI7}, \ce{Tl2O}, \ce{La2GeI2}, and \ce{TiNCl}, in order of increasing 0.1-eV band-edge metric $\langle g_{xx}\rangle_{\Delta}$ indicated by the arrow. Dashed lines mark the lowest exciton. The upper part lists the $\Gbar_{x,\Delta}$, $\langle g_{xx}\rangle_{\Delta}$, and $\langle W\rangle_{300\,\mathrm K}$ of the four materials.
\textbf{b} $\langle W\rangle_{300\,\mathrm K}$ of Equation~\eqref{eq:wboltz} against the 0.1-eV band-edge metric for the 25 spectra of 23 monolayers (circles direct, squares quasi-direct or indirect; ``($y$)'' marks a field along $y$). The color of each marker in \textbf{b}--\textbf{f} is this quantum metric. Panel \textbf{b} names all 25 spectra; \textbf{c}--\textbf{f} name only the materials discussed in the text and a few outliers.
\textbf{c} $\langle W\rangle_{300\,\mathrm K}$ against the IP edge conductance along the field, $\Gbar_{p,\Delta}$ of Equation~\eqref{eq:windowg}, for the 0.1-eV window.
\textbf{d} Weight of the strongest bound exciton against the quantum metric in a 0.25-eV window.
\textbf{e} $\langle g_{\hat{\mathbf e}}\rangle_S$ of Equation~\eqref{eq:wbound}, averaged over all levels below the quasiparticle gap, against the 0.5-eV metric.
\textbf{f} Weight of the strongest bound exciton against its bound of Equation~\eqref{eq:wbound}, evaluated with the BSE eigenvectors.
The solid line marks the bound, the shaded region lies above the bound, and the dotted lines mark 50\% and 10\% of it.
\textbf{g} $\rho$ of $\langle W\rangle_{300\,\mathrm K}$ (blue) and $W_{\rm sb}$ (green) with the band-edge metric against the window width $\Delta$; the dashed lines are the corresponding $r_{\log}$, the shaded band is the 95\% bootstrap interval of $\rho$ for $\langle W\rangle_{300\,\mathrm K}$.
Dotted lines in \textbf{b}--\textbf{e}: equality (\textbf{e}) or slope one through the geometric mean of the points (\textbf{b}--\textbf{d}). $r_{\log}$: Pearson correlation of the logarithms; $\rho$: Spearman rank correlation.}
\label{fig:bse_brightness}
\end{figure}

The quantum metric in the bound in Equation~\eqref{eq:wbound} indicates a potential correlation between the QM and the exciton weight. However, it is unclear how they correlate and whether the IP QM can be used to predict the exciton weight.
Figure~\ref{fig:bse_brightness}a shows the optical spectra from $GW$-BSE of some of the candidates with the strongest IP optical conductance near the band edge. \ce{La2GeI2} and \ce{Tl2O} are the brightest at the IP level, with a large edge-averaged QM of $\langle g_{xx}\rangle_{0.1\,\mathrm{eV}}=10.5$ and $8.4$~\AA$^2$, respectively (Table~\ref{tab:bse_candidates}).
Their strongest bound bright excitons lie at 0.70 and 1.21~eV, only 15 and 27~meV above the lowest excitons, which makes them potential bright-exciton emitters.

\ce{Ta3SeI7} and \ce{TiNCl} show contrasting behaviors, in which the edge conductance and the QM disagree. \ce{Ta3SeI7}, of the \ce{M3PQ7} class, has a large IP $\Gbar_x$, due to a large JDOS and a nested band edge, but a relatively small QM of $\langle g_{xx}\rangle_{0.1\,\mathrm{eV}}=0.29$~\AA$^2$. Its lowest excitons are dark, with a thermally accessible exciton weight 500 times below that of \ce{Tl2O} and 240 times below that of \ce{MoS2}. These are strongly bound and localized Frenkel-like excitons that emerge from the flat band edge,\cite{Wang2024FlatBands} as in \ce{CrI3}.\cite{Wu2019CrI3} \ce{TiNCl} ($72~\mu$S, 14.2~\AA$^2$) has an IP optical conductance 1.5 times smaller than that of \ce{Ta3SeI7}, but a strong exciton at 1.13~eV gives it a thermally accessible exciton weight 900 times larger, one of the largest of the set. Across the four materials in Figure~\ref{fig:bse_brightness}a, $\langle W\rangle_{300\,\mathrm K}$ follows the order of the band-edge QM and not that of $\Gbar_x$.

The band-edge quantum metric at the IP level ranks the exciton weights.
We solve the $GW$-BSE with SOC for 22 monolayers plus \ce{MoS2}, 25 spectra in total.  We compute both in-plane polarizations, $x$ and $y$, for the two anisotropic materials \ce{TiNCl} and \ce{TeRhCl}. The 0.1-eV window IP quantum metric $\langle g_{pp}\rangle_{0.1\,\mathrm{eV}}$ is highly correlated with the thermally accessible exciton weight.
The Spearman rank correlation is $\rho=0.90$, and the Pearson correlation of the logarithms is $r_{\log}=0.85$ (see Figure~\ref{fig:bse_brightness}b and Supplementary Note~7).
The JDOS is anticorrelated with the exciton brightness, $\rho=-0.46$ (95\% bootstrap interval $-0.74$ to $-0.12$), and the IP optical conductance along the field, $\Gbar_{p,\Delta}$, has little predictive value, $\rho=0.44$ ($-0.09$ to $0.78$). See Figure~\ref{fig:bse_brightness}c and Supplementary Note~7.
The weight of the strongest bound exciton, $W_{\rm sb}$, of each material also correlates with the band-edge QM. Unlike the thermally accessible exciton, which is the lowest-energy one, the strongest bound exciton can have a higher energy, which is captured by a wider band-edge window.

\subsection{Origin of the correlation and role of the energy window}

Why does an IP quantity rank the exciton weights? As noted before, the $G_0W_0$ calculation keeps the DFT wavefunctions, so the exciton $\langle g_{\hat{\mathbf e}}\rangle_S$ and the IP $\langle g_{\hat{\mathbf e}}\rangle_\Delta$ are two averages of the same $g^{vc}_{\hat{\mathbf e}}(\mathbf k)$.
In Figure~\ref{fig:bse_brightness}e, we show that the two indicators are highly correlated: the $\langle g\rangle_S$ over all bound exciton levels has a correlation of $\rho=0.94$ and $r_{\log}=0.96$ with the IP $\langle g\rangle_\Delta$ of a 0.5-eV window.
The IP quantum metric over a window that captures most of the bound excitons can therefore approximate $\langle g\rangle_S$, the upper bound of $g^{\rm eff}_S$ in Equation~\eqref{eq:geff}.
The exciton binding energies and weights also change little when the quasiparticle band gap changes (see Supplementary Note~10.6 for the example of \ce{InTeI}).

We test the bound in Equation~\eqref{eq:wbound} for the strongest bound excitons.
All states fall within the bound, as they must. The monolayers with flat band edges, such as \ce{Ta3SeI7}, host excitons that are localized in real space, with a large $\kappa_S^2$ and a small $\langle g_{\hat{\mathbf e}}\rangle_S$, reaching only 6--19\% of the bound, against 50--77\% for the monolayers with dispersive edges, such as \ce{ZrNCl}, \ce{HfBrN}, \ce{TiNCl}, \ce{La2GeI2}, and \ce{Tl2O} (Figure~\ref{fig:bse_brightness}f and Supplementary Fig.~5a). The $\langle g_{\hat{\mathbf e}}\rangle_S$ and $\kappa_S^2$ are anticorrelated ($\rho=-0.74$; Supplementary Fig.~5b).

The choice of the window for evaluating the quantum metric matters. For $\langle W\rangle_{300\,\mathrm K}$, $\rho$ and $r_{\log}$ are stable for windows from 0.02 to 0.1~eV, fluctuate slightly between 0.1 and 0.25~eV, and decrease for wider windows, to 0.83 and 0.78 at 0.5~eV and further to 0.57 and 0.50 at 2~eV (Figure~\ref{fig:bse_brightness}g). A narrow window of 0.02--0.1~eV is therefore the most informative for predicting $\langle W\rangle_{300\,\mathrm K}$ from the IP QM. For $W_{\rm sb}$, the trend is slightly different.
The $\rho$ increases from 0.78 to 0.82 as the window widens from 0.02 to 0.1~eV and then saturates, whereas $r_{\log}$ increases sharply from 0.1 to 0.2~eV, where the window starts to capture the strongest bound excitons of some materials. Both decrease when the window is enlarged further. Figure~\ref{fig:bse_brightness}d shows the correlation between $W_{\rm sb}$ and $\langle g\rangle_\Delta$ for the 0.25-eV window.

Windows of different width capture excitons of different binding energy and order. For the 25 BSE spectra, the 0.1-eV edge-averaged QM spans six orders of magnitude, from $7\times10^{-5}$ to 72~\AA$^2$, and the 0.5-eV one only two, from 0.06 to 13~\AA$^2$. The 0.1-eV window more likely captures the $1s$ exciton with the highest binding energy (lowest energy), while the wider 0.5-eV window covers more higher-order bound excitons with lower binding energy, such as the $p$ and $d$ excitons, which include the strongest bound excitons for some materials (Supplementary Note~10.2).

A two-band model illustrates the mechanism. Around the direct-gap extremum $\mathbf k_0$ the bands are parabolic, and a transition at distance $q$ lies $\varepsilon=\Delta_{cv}(\mathbf k_0+\mathbf q)-E_g^{\dir}=\hbar^2q^2/2\mu$ above the gap, with $\mu$ the reduced mass.
We expand the Berry connection along the field as $d(\mathbf q)\equiv\hat{\mathbf e}\cdot\boldsymbol{\mathcal A}_{vc}(\mathbf k_0+\mathbf q)=d_0+\mathbf d_1\cdot\mathbf q+\dots$. When its lowest non-vanishing term is of order $n$, the quantum metric averaged over the direction of $\mathbf q$ is $g(\varepsilon)=a_n^2q^{2n}\propto\varepsilon^{n}$, with $a_0=|d_0|$ and $a_1^2=|\mathbf d_1|^2/2$. The JDOS of a parabolic band pair is constant in two dimensions, so the quantum metric averaged over a window $\Delta$ is
\begin{equation}
\langle g\rangle_{\mathrm{\Delta}}=\frac{1}{\Delta}\int_0^{\Delta}g(\varepsilon)\,\dd\varepsilon=\frac{a_n^2}{n+1}\left(\frac{2\mu}{\hbar^2}\right)^{n}\Delta^{n}\propto\Delta^{n}.
\label{eq:g-window-power}
\end{equation}
Equation~\eqref{eq:g-window-power} gives $\langle g\rangle_{0.1\,\mathrm{eV}}/\langle g\rangle_{0.5\,\mathrm{eV}}=5^{-n}$: the ratio is 1 for an allowed edge ($n=0$, $d_0\neq0$), $1/5$ for a first-order forbidden edge ($n=1$, $d_0=0$), and $1/25$ for a second-order forbidden edge ($n=2$).
In real materials, five of the 25 spectra have $\langle g_{pp}\rangle_{0.1\,\mathrm{eV}}/\langle g_{pp}\rangle_{0.5\,\mathrm{eV}}<0.5$: in all five the lowest exciton is dark and the thermally accessible weight $\langle W\rangle_{300\,\mathrm K}$ is relatively small (see Supplementary Note~10.2 for details).

\subsection{Monolayers with bright excitons in the visible range}
\label{sec:candidates}

\begin{figure}[tbp]
\centering
\includegraphics[width=0.95\linewidth]{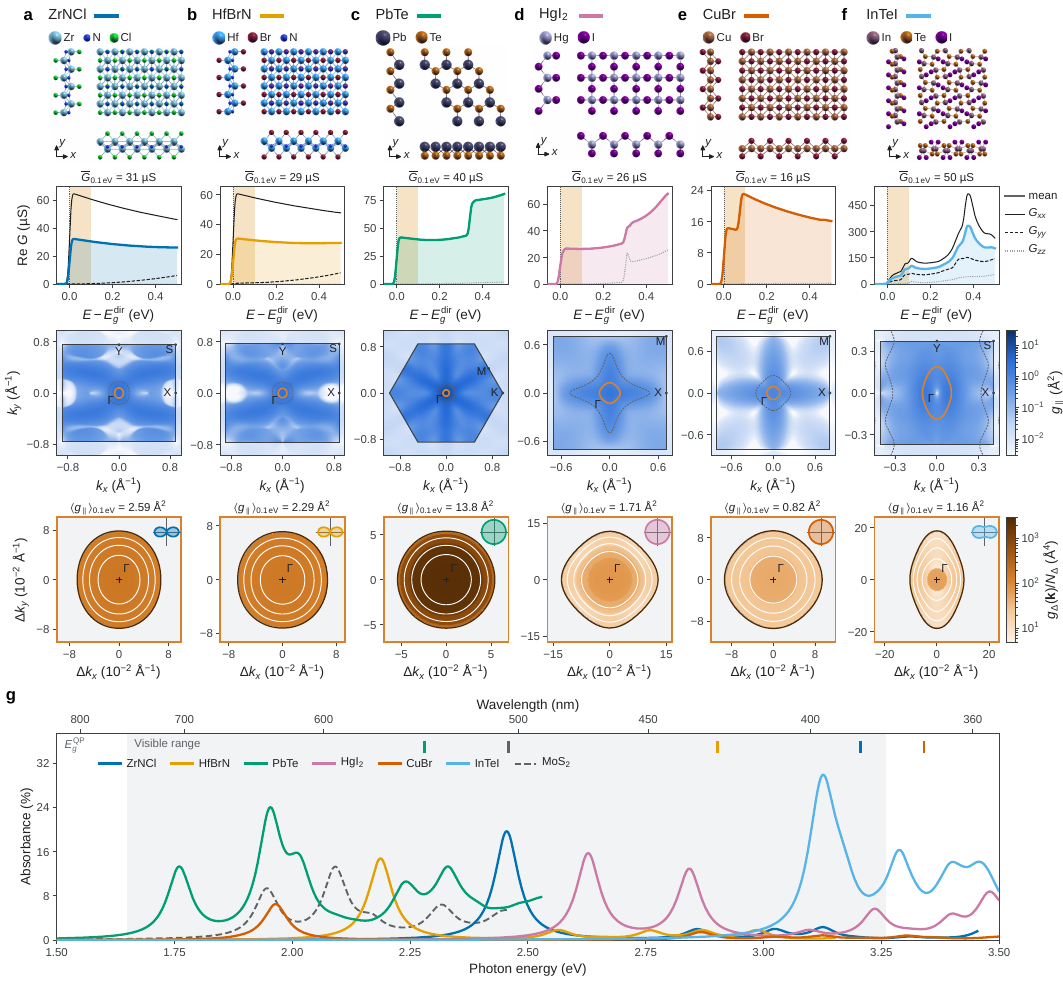}
\caption{\textbf{From the independent-particle optical edge to the exciton spectra of the six visible-range candidates.} \textbf{a}--\textbf{f} One column each for \ce{ZrNCl}, \ce{HfBrN}, \ce{PbTe}, \ce{HgI2}, \ce{CuBr}, and \ce{InTeI}. First row: side and top views of the relaxed monolayer, with the colors of the elements given above the views; the arrows give the axes $x$ and $y$ of the top view, parallel to $k_x$ and $k_y$ below. Second row: real part of the independent-particle sheet conductance near the minimum direct gap, with the in-plane mean (thick colored line), $G_{xx}$ (solid), $G_{yy}$ (dashed), and the out-of-plane $G_{zz}$ (dotted); the 0.1-eV window is shaded, and its mean $\Gbar_\Delta$ is given above the frame. Third row: transition-averaged quantum metric over the Brillouin zone (black outline), the mean of $g_\parallel^{vc}(\mathbf k)$ over the four pairs between the two highest valence and the two lowest conduction spinor bands;
the orange line marks the 0.1-eV window, and the dashed line marks vertical transitions 0.5~eV above $E_g^{\dir}$. Fourth row: enlarged view of the window around $\Gamma$, showing the contribution of each $\mathbf k$ to the window average, $g_\Delta(\mathbf k)/N_\Delta$ (defined in the text), whose integral over $\mathbf k$ is the $\gcond$ given above the frame;
white contours lie 25, 50, and 75~meV above $E_g^{\dir}$. The inset is a polar plot of $\langle g_{xx}\rangle_{\mathrm{\Delta}}\cos^2\varphi+\langle g_{yy}\rangle_{\mathrm{\Delta}}\sin^2\varphi$.
\textbf{g} Normal-incidence $GW$--Bethe--Salpeter absorbance of the six monolayers, each in the color of the bar beside its name, and of \ce{MoS2} (dashed), against the photon energy (wavelength on the upper axis; the shaded band is the visible range). Each spectrum of the six monolayers is drawn up to 0.25~eV above its quasiparticle direct gap, marked by a short tick; that of \ce{MoS2} ends at its gap.
}
\label{fig:showcase}
\end{figure}

Among the 22 monolayers, we highlight the candidates that are potential light emitters in the visible range.
The eight computed monolayers among the ten with the largest metric all have bright excitons (Table~\ref{tab:bse_candidates}), four of them in the infrared (0.16--1.19~eV), and we expect bright excitons in \ce{TiBrN} and \ce{ZrBrN} as well (Supplementary Table~4).
Figure~\ref{fig:showcase}a--f shows the six candidates in the visible range: their structures, the IP optical edge, and the quantum metric of the band-edge transitions over the Brillouin zone and inside the 0.1-eV window. Figure~\ref{fig:showcase}g shows their $GW$-BSE absorbance next to that of \ce{MoS2}.
The third row of Figure~\ref{fig:showcase} shows the transition-averaged QM between the two highest valence bands ($v_1,v_2$) and the two lowest conduction bands ($c_1,c_2$), $\tfrac14\sum_{v\in\{v_1,v_2\}}\sum_{c\in\{c_1,c_2\}}g_\parallel^{vc}(\mathbf k)$. The fourth row plots the contribution of each $\mathbf k$ to the average over the 0.1-eV window, $g_\Delta(\mathbf k)/N_\Delta$, where $g_\Delta(\mathbf k)=\sum_{vc\in\Delta}g_\parallel^{vc}(\mathbf k)$ runs over the $n_\Delta(\mathbf k)$ transitions inside the window at $\mathbf k$ and $N_\Delta=\int n_\Delta(\mathbf k)\,\dd^2k$, so that $\int g_\Delta(\mathbf k)/N_\Delta\,\dd^2k=\gcond$.

Three of the six, \ce{ZrNCl}, \ce{HfBrN}, and \ce{PbTe}, are candidates for light emission in the visible range. Their 0.1-eV window is a single small pocket at $\Gamma$ with a large quantum metric (Figure~\ref{fig:showcase}a--c). The lowest exciton of \ce{PbTe} is bright, and in \ce{ZrNCl} and \ce{HfBrN} a bright level lies only 16 and 14~meV above the dark lowest one, within $k_BT$ at room temperature and close to the 12~meV of \ce{MoS2}. Their thermally accessible exciton weights are 1.4--2.1 times that of \ce{MoS2}. \ce{ZrNCl} and \ce{HfBrN} respond to a single in-plane polarization, while \ce{PbTe} is isotropic.

The other three, \ce{HgI2}, \ce{CuBr}, and \ce{InTeI}, would serve as absorbers rather than emitters. Their 0.1-eV window covers a larger region of the Brillouin zone with a smaller QM (Figure~\ref{fig:showcase}d--f).
The lowest exciton is dark in \ce{HgI2} and \ce{InTeI}, with the first bright one 65 and 127~meV above it, and only weakly bright in \ce{CuBr}. The thermally accessible exciton weights of \ce{HgI2}, \ce{CuBr}, and \ce{InTeI} are only 38\%, 4.1\%, and 1.3\% of that of \ce{MoS2}, which limits their emission at room temperature. However, \ce{HgI2} absorbs 16\% of normally incident light at 2.63~eV and \ce{InTeI} 30\% at 3.1~eV, more than the 9\% and 13\% at the A and B excitons of \ce{MoS2}, and \ce{CuBr} absorbs 6.5\% at 1.96~eV, making them potential visible light absorbers (Figure~\ref{fig:showcase}g).

\begin{table}[htbp]
\centering
\caption{\textbf{$GW$--Bethe--Salpeter excitons of 22 shortlisted monolayers and \ce{MoS2}.} Rows are ordered by the exciton brightness $\langle W\rangle_{300\,\mathrm K}$ of Equation~\eqref{eq:wboltz}. $p$ is the in-plane field direction. $E_g^{\rm QP}$ is the quasiparticle direct gap and $E_0$ the lowest exciton, so that $E_g^{\rm QP}-E_0$ is its binding energy; $E_{b1}$ is the first bright exciton, with at least $10^{-3}$ of the strongest intensity, in bold where it lies within 0.02~eV of the visible range (1.6--3.3~eV); $W_{\rm sb}$ is the weight of the strongest bound exciton below $E_g^{\rm QP}$. Weights are in eV\,\AA{} for the field direction $p$, and $\langle g_{pp}\rangle_{\Delta}$ is the band-edge quantum metric for the same direction. $\Gbar_{p}$ is the independent-particle (IP) edge conductance along $p$. D, QD, and I denote direct, quasi-direct, and indirect gaps with spin--orbit coupling. \ce{MoS2} is the reference. The number after each formula is its identifier in the Materials Cloud 2D database (MC2D). $^\dagger$ See Supplementary Table~6 for details.
Settings and further exciton data, with the polarization contrast of the IP edge and the exfoliation energy of each layer, are in Supplementary Tables~6 and~7.}
\label{tab:bse_candidates}
\footnotesize
\setlength{\tabcolsep}{4pt}
\begin{tabular}{lcc rrrrrrr}
\toprule
Material & $p$ & Type & $E_g^{\rm QP}$ & $E_0$ & $E_{b1}$ & $\langle W\rangle_{300\,\mathrm K}$ & $W_{\rm sb}$ & $\langle g_{pp}\rangle_{\Delta}$ & $\Gbar_{p}$ \\
 (MC2D-id)& & & (eV) & (eV) & (eV) & (eV\,\AA) & (eV\,\AA) & (\AA$^2$) & ($\mu$S) \\
\midrule
\ce{KCdAs} (2362)$^{\dagger}$ & $x$ & D & 0.34 & 0.16 & 0.16 & 0.68 & 1.26 & 72.39 & 35.7 \\
\ce{TiNCl} (114) & $x$ & D & 1.63 & 1.13 & 1.13 & 0.48 & 2.06 & 14.22 & 71.8 \\
\ce{La2GeI2} (157) & $x$ & I & 0.98 & 0.69 & 0.69 & 0.28 & 5.14 & 10.54 & 234.8 \\
\ce{PbTe} (224) & $x$ & QD & 2.28 & 1.76 & \textbf{1.76} & 0.27 & 1.62 & 6.90 & 39.7 \\
\ce{Tl2O} (219) & $x$ & D & 1.64 & 1.18 & 1.19 & 0.27 & 3.23 & 8.40 & 217.1 \\
\ce{ZrNCl} (2546) & $x$ & D & 3.21 & 2.44 & \textbf{2.44} & 0.19 & 1.18 & 2.59 & 61.2 \\
\ce{HfBrN} (53) & $x$ & D & 2.90 & 2.17 & \textbf{2.18} & 0.18 & 0.97 & 2.27 & 57.7 \\
\ce{MoS2} (204) & $x$ & D & 2.46 & 1.93 & \textbf{1.95} & 0.13 & 0.87 & 2.46 & 62.4 \\
\ce{CdIBr} (2344) & $x$ & D & 4.68 & 3.63 & 3.65 & 0.049 & 0.25 & 0.41 & 11.2 \\
\ce{HgI2} (174) & $x$ & D & 3.84 & 2.56 & \textbf{2.63} & 0.048 & 0.87 & 0.86 & 25.7 \\
\ce{IrI3} (2112) & $x$ & QD & 3.00 & 1.58 & \textbf{1.58} & 0.034 & 0.31 & 0.064 & 65.0 \\
\ce{MgCl2} (90) & $x$ & D & 9.40 & 7.57 & 7.58 & 0.026 & 0.88 & 0.27 & 40.5 \\
\ce{Mg(AlSe2)2} (433)$^{\dagger}$ & $x$ & D & 2.67 & 2.18 & \textbf{2.18} & 0.025 & 0.10 & 0.52 & 4.7 \\
\ce{KPt2Se3} (1230)$^{\dagger}$ & $x$ & D & 2.19 & 1.55 & \textbf{1.59} & 0.010 & 1.50 & 0.53 & 40.2 \\
\ce{CuBr} (46) & $x$ & D & 3.34 & 1.89 & \textbf{1.89} & $5.2\times10^{-3}$ & 0.49 & 0.41 & 16.1 \\
\ce{InTeI} (510) & $x$ & D & 3.81 & 2.97 & \textbf{3.10} & $1.7\times10^{-3}$ & 0.55 & 0.83 & 71.8 \\
\ce{InSiTe3} (303) & $x$ & I & 1.98 & 1.43 & 1.47 & $1.5\times10^{-3}$ & 0.12 & 0.27 & 17.2 \\
\ce{Ta3SeI7} (491)$^{\dagger}$ & $x$ & QD & 1.62 & 0.37 & 0.38 & $5.2\times10^{-4}$ & 0.20 & 0.29 & 106.3 \\
\ce{ScAg(PSe3)2} (1247)$^{\dagger}$ & $x$ & QD & 3.09 & 2.23 & \textbf{2.25} & $1.9\times10^{-4}$ & 0.47 & 0.17 & 82.6 \\
\ce{TiNCl} (114) & $y$ & D & 1.63 & 1.13 & 1.57 & $1.5\times10^{-4}$ & 0.20 & 0.046 & 0.24 \\
\ce{TeRhCl} (122) & $x$ & D & 2.14 & 1.24 & 1.36 & $1.2\times10^{-4}$ & 0.22 & $5.1\times10^{-4}$ & 0.018 \\
\ce{NbI2O} (1120) & $x$ & D & 2.37 & 1.38 & 1.53 & $1.1\times10^{-4}$ & 0.07 & $4.6\times10^{-3}$ & 0.080 \\
\ce{Nb3SBr7} (1712) & $x$ & D & 2.10 & 0.43 & 1.05 & $5.3\times10^{-5}$ & 0.35 & 0.34 & 123.0 \\
\ce{TeRhCl} (122) & $y$ & D & 2.14 & 1.24 & 1.37 & $2.7\times10^{-5}$ & 0.11 & 0.041 & 1.5 \\
\ce{LaIO} (190) & $x$ & D & 7.48 & 6.63 & 6.91 & $1.3\times10^{-6}$ & 0.20 & $7.0\times10^{-5}$ & 0.0047 \\
\bottomrule
\end{tabular}
\end{table}

\section{Discussion}

The weight of an exciton is bounded by the quantum metric of the transitions it is built from.
At the IP level, the QM of a 0.1-eV edge window ranks the thermally accessible exciton weight ($\rho=0.90$) at a small fraction of the cost of a $GW$-BSE calculation. The ranking holds as long as the quasiparticle correction keeps the DFT wavefunctions, as $G_0W_0$ does. The correlation weakens for wider windows, and the IP edge conductance ranks the exciton weight less well.
We screened the MC2D for 55 dynamically stable monolayers beyond the TMDs with direct or quasi-direct gaps and computed their IP edge conductance and the band-edge quantum metric.
We then performed $GW$-BSE calculations for 23 monolayers, highlighting \ce{ZrNCl}, \ce{HfBrN}, and \ce{PbTe} as visible-range candidates, and \ce{TiNCl}, \ce{Tl2O}, \ce{La2GeI2}, and \ce{KCdAs} as infrared candidates for experimental validation.
The exciton energies are those of free-standing monolayers at the $G_0W_0$ level, without substrate screening.
Finite-momentum excitons, carrier relaxation, and nonradiative losses, which also affect the emission,\cite{Wang2018RMP}  are not considered in this work.

How the number of layers changes the quantum metric of the band-edge transitions, and with it the exciton brightness, remains little explored. Of the 132 bulk--monolayer pairs that we computed at the scalar-relativistic level, 19 change from an indirect parent to a direct monolayer, as \ce{MoS2} does (Supplementary Note~3). \ce{TeRhCl} becomes direct as a monolayer, yet its band-edge quantum metric remains small, which yields dark low-energy excitons.
We give a layer-dependent Wannier model derived from bulk \ce{TeRhCl} that traces the band-gap crossover to the interlayer couplings (Supplementary Note~3), which can serve as a starting point for studying the layer dependence of the quantum metric.

\section{Methods}

\subsection{Density functional theory calculations and Wannier models}

Starting monolayer structures come from the MC2D.\cite{Mounet2018,Campi2023} Calculations are run as AiiDA workflows.\cite{Huber2020} At the scalar-relativistic stage, we use Quantum ESPRESSO\cite{Giannozzi2017} with the PBEsol functional and the SSSP~1.3 PBEsol efficiency pseudopotentials,\cite{Prandini2018} following the balanced protocol of \texttt{aiida-quantumespresso}\cite{Nascimento2026Protocols} with $k$-point spacing 0.15~\AA$^{-1}$ and cold smearing 0.02~Ry. Phonons are computed using density functional perturbation theory with the two-dimensional Coulomb treatment, and a monolayer is dynamically stable when no interpolated branch lies below $-0.05$~THz. The calculation protocol and the method for obtaining the correct Fermi level for narrow-gap systems are described in Supplementary Note~1.

The fully relativistic calculations use noncollinear PBE with SOC and the PseudoDojo~0.4 fully relativistic standard pseudopotentials,\cite{vanSetten2018} supplemented by the SG15 La pseudopotential\cite{SchlipfGygi2015SG15} and a Yb pseudopotential generated with ONCVPSP.\cite{Hamann2013} The Wannier Hamiltonians are built with Wannier90\cite{Pizzi2020} through the projectability-disentanglement workflow and its spinor extension,\cite{Qiao2023,Jiang2025} with the moderate protocol of \texttt{aiida-wannier90-\allowbreak workflows} and atomic-orbital projections matched to the pseudopotentials (Supplementary Note~2).

\subsection{Independent-particle optical response}

The independent-particle sheet conductance is evaluated as a direct Kubo sum over the vertical valence-to-conduction transitions of the Wannier-interpolated bands, with the interband matrix elements obtained from the Wannier Hamiltonian and position matrices (Supplementary Note~4). The sum runs on a full-BZ mesh with a target spacing of 0.01~\AA$^{-1}$ and a Gaussian kernel of width $\eta=10$~meV (Supplementary Note~8). The window-averaged quantum metric and JDOS are sums over the same transitions on the same mesh.
The spectra plotted in Figure~\ref{fig:showcase} and in Supplementary Data~1 use a denser mesh (Supplementary Note~8).

\subsection{$GW$ and Bethe--Salpeter calculations}

The excitonic spectra of the 23 monolayers of Figure~\ref{fig:bse_brightness} are computed with Yambo\cite{Sangalli2019Yambo} through the AiiDA--Yambo workflows,\cite{Bonacci2023AiidaYambo} with SOC, from Quantum ESPRESSO ground states with fully relativistic norm-conserving pseudopotentials of the SG15\cite{SchlipfGygi2015SG15} or PseudoDojo\cite{vanSetten2018} sets.
We keep the shallow semicore shells in the valence wherever a pseudopotential allows it and include the non-linear core correction in $V_{xc}$ (Supplementary Notes~10.5 and~10.6).
The quasiparticle energies are obtained at the $G_0W_0$ level with the plasmon-pole approximation and the slab Coulomb cutoff. The full $\mathbf k$- and band-resolved quasiparticle energies enter the BSE, which is solved in the Tamm--Dancoff approximation except for \ce{KCdAs}. The in-plane field is along the Cartesian $x$ axis of the cell, and also along $y$ for \ce{TiNCl} and \ce{TeRhCl}. All other settings are listed in Supplementary Note~10.4 and Supplementary Table~6.

\subsection{Statistical analysis}

We quantify each correlation by the Spearman rank coefficient $\rho$ and by the Pearson coefficient of the logarithms, $r_{\log}$. The sample is the 25 $GW$-BSE spectra of the 23 monolayers. The 95\% intervals of $\rho$ are percentile intervals of a bootstrap with 4000 resamples, in which we resample the 23 materials with replacement.
All coefficients are listed in Supplementary Note~7 and Supplementary Table~5.

\section*{Data availability}
All the source data are deposited on the Materials Cloud Archive.\cite{LiuMarzari2026MCA}
Data sheets of the 55 shortlisted monolayers, with their structures, bands, phonons, independent-particle optical spectra and related properties are provided as Supplementary Data~1.

\section*{Code availability}
Quantum ESPRESSO\cite{Giannozzi2017} (\url{https://www.quantum-espresso.org}), Wannier90\cite{Pizzi2020} (\url{https://wannier.org}), and Yambo\cite{Sangalli2019Yambo} (\url{https://www.yambo-code.eu}) are open-source codes. The calculations were run with AiiDA\cite{Huber2020} (\url{https://aiida.net}) through the \texttt{aiida-quantumespresso}\cite{Nascimento2026Protocols} (\url{https://github.com/aiidateam/aiida-quantumespresso}), \texttt{aiida-wannier90-workflows}\cite{Qiao2023,Jiang2025} (\url{https://github.com/aiidateam/aiida-wannier90-workflows}), and \texttt{aiida-yambo}\cite{Bonacci2023AiidaYambo} (\url{https://github.com/yambo-code/aiida-yambo}) plugins. The post-processing scripts used in this work are available from the corresponding author upon request.

\section*{Acknowledgements}
The authors thank M. Bonacci, J. Qiao, C. Lin, J. Coleman, Z. Sofer, O. Yazyev and E. Kioupakis for helpful discussions. This work was supported by the Swiss National Science Foundation (project 215040) and Horizon Europe 2D-PRINTABLE (101135196).

\section*{Author contributions}
B.L. and N.M. designed the study. B.L. performed the calculations, analyzed the results and wrote the first version of the manuscript. Both authors discussed the results and finalized the manuscript. N.M. acquired funding and supervised the research.

\section*{Competing interests}
The authors declare no competing interests.

\clearpage
\makeatletter
\input{size11.clo}
\newgeometry{margin=24mm}
\topskip 11\p@ \maxdepth .5\topskip \@maxdepth\maxdepth
\normalsize
\leftmargini 27.37506pt \leftmarginii 24.09003pt \leftmarginiii 20.47649pt \leftmarginiv 18.615pt
\leftmarginv 10.95003pt \leftmarginvi 10.95003pt \labelsep 5.475pt \labelwidth 21.90005pt
\@listi
{\@listi \global\bibsep\itemsep \global\advance\bibsep by\parsep}
\heavyrulewidth 0.87105pt \lightrulewidth 0.54442pt \cmidrulewidth 0.32661pt
\belowrulesep 3.06367pt \aboverulesep 1.88533pt \cmidrulekern 5.44394pt \defaultaddspace 5.44394pt
\renewcommand*{\l@section}{\@dottedtocline{1}{0em}{10.8em}}
\renewcommand*{\l@subsection}{\@dottedtocline{2}{1.5em}{12em}}
\renewcommand\section{\@startsection{section}{1}{\z@}{-3.5ex \@plus -1ex \@minus -.2ex}{2.3ex \@plus.2ex}{\normalfont\Large\bfseries\raggedright}}
\renewcommand\subsection{\@startsection{subsection}{2}{\z@}{-3.25ex\@plus -1ex \@minus -.2ex}{1.5ex \@plus .2ex}{\normalfont\large\bfseries\raggedright}}
\nmv@activate
\global\@topnum\z@
\makeatother
\microtypesetup{activate=true}
\useOriginalUrlSetting
\Urlmuskip=0mu
\setlength{\parskip}{3.81082pt}
\setlength{\parindent}{13.06541pt}
\setcounter{secnumdepth}{3}
\setcounter{section}{0}
\setcounter{equation}{0}
\setcounter{figure}{0}
\setcounter{table}{0}
\renewcommand{\thesection}{Supplementary Note \arabic{section}}
\renewcommand{\theequation}{\arabic{equation}}
\renewcommand{\thetable}{\arabic{table}}
\renewcommand{\tablename}{Supplementary Table}
\renewcommand{\thefigure}{\arabic{figure}}
\renewcommand{\figurename}{Supplementary Figure}
\renewcommand{\refname}{Supplementary References}
\renewcommand{\theHsection}{SI.\arabic{section}}
\renewcommand{\theHequation}{SI.\arabic{equation}}
\renewcommand{\theHfigure}{SI.\arabic{figure}}
\renewcommand{\theHtable}{SI.\arabic{table}}
\addtocontents{toc}{\protect\setcounter{tocdepth}{3}}
\null
\vskip 2em
\begin{center}
{\LARGE\pdfbookmark[0]{Supplementary Information}{supplementary-information}Supplementary Information for ``Quantum-metric-driven search for bright excitons in two-dimensional semiconductors''\par}
\vskip 1.5em
{\large\lineskip .5em
\begin{tabular}[t]{c}
Binbin Liu$^{1}$ and Nicola Marzari$^{1,2,3}$\\[0.8em]
\begin{minipage}{0.92\linewidth}\centering\small\itshape
$^{1}$Theory and Simulation of Materials (THEOS), and National Centre for Computational Design and Discovery of Novel Materials (MARVEL), \'Ecole Polytechnique F\'ed\'erale de Lausanne, CH-1015 Lausanne, Switzerland\\[0.3em]
$^{2}$Laboratory for Materials Simulations (LMS), Paul Scherrer Institut, CH-5232 Villigen PSI, Switzerland\\[0.3em]
$^{3}$Theory of Condensed Matter, Cavendish Laboratory, University of Cambridge, Cambridge CB3 0US, United Kingdom
\end{minipage}
\end{tabular}\par}
\vskip 1em
\end{center}
\par
\vskip 1.5em

\tableofcontents

\section{Screening details and calculation protocols}
\label{sec:ledger}

This section documents the screening details. The starting point is a frozen set of 2702 relaxed monolayers of the Materials Cloud 2D database (MC2D).\cite{SI:Mounet2018,SI:Campi2023} Supplementary Table~\ref{tab:ledger} lists the number of entries of each stage of the screening and the classes of the 55 shortlisted monolayers, which we call the optical set below.

\begin{longtable}{>{\raggedright\arraybackslash}p{0.30\linewidth}r>{\raggedright\arraybackslash}p{0.49\linewidth}}
\caption{Screening stages, counts, and criteria.}\label{tab:ledger}\\
\toprule Stage & Count & Criterion\\\midrule\endfirsthead
\toprule Stage & Count & Criterion\\\midrule\endhead
Relaxed MC2D snapshot & 2702 & Initial dataset\\
Cell size & 1370 & $N_{\rm atom}\le 12$\\
Magnetism & 1170 & Non-magnetic or unknown magnetic state in MC2D\\
Exfoliability & 683 & DF2-C09 binding energy below 30 or rVV10 below 35~meV/\AA$^2$\\
Prototype & 469 & Member of one of the 92 selected structural prototypes (see Prototype selection below)\\
Electronic screening & 148 & Direct or quasi-direct gap on the scalar-relativistic path; metals (odd electron count or fundamental gap below 0.1~eV) are excluded\\
Target set & 132 & 73 direct and 59 quasi-direct monolayers with converged monolayer and bulk-parent band calculations; 3 attempted runs did not converge and 13 candidates were not computed (listed below)\\
DFPT phonons & 119 & Converged dispersions from density-functional perturbation theory (DFPT): 75 with no branch below $-0.05$~THz (classified as stable) and 44 unstable; 13 phonon calculations failed\\
Final shortlist & 55 & Dynamically stable monolayers beyond the transition-metal dichalcogenides (TMDs), for the optical calculations with spin--orbit coupling (SOC). Of the 75 stable monolayers, 19 previously studied as optical monolayers are set aside (the six Mo and W dichalcogenides and 13 others, such as hexagonal BN), together with \ce{LuOBr}, whose orbital projection did not converge
 \\
SOC gap classes & 35 / 17 / 3 & Direct / quasi-direct / indirect with the 1- and 60-meV thresholds\\
IP classes at 0.10 eV & 7 / 8 / 40 & IP-dark / IP-weak / IP-bright (IP: independent-particle) with the 0.1- and 5-$\mu$S thresholds\\
\bottomrule
\end{longtable}

\begin{figure}[htbp]
\centering
\includegraphics[width=0.95\linewidth]{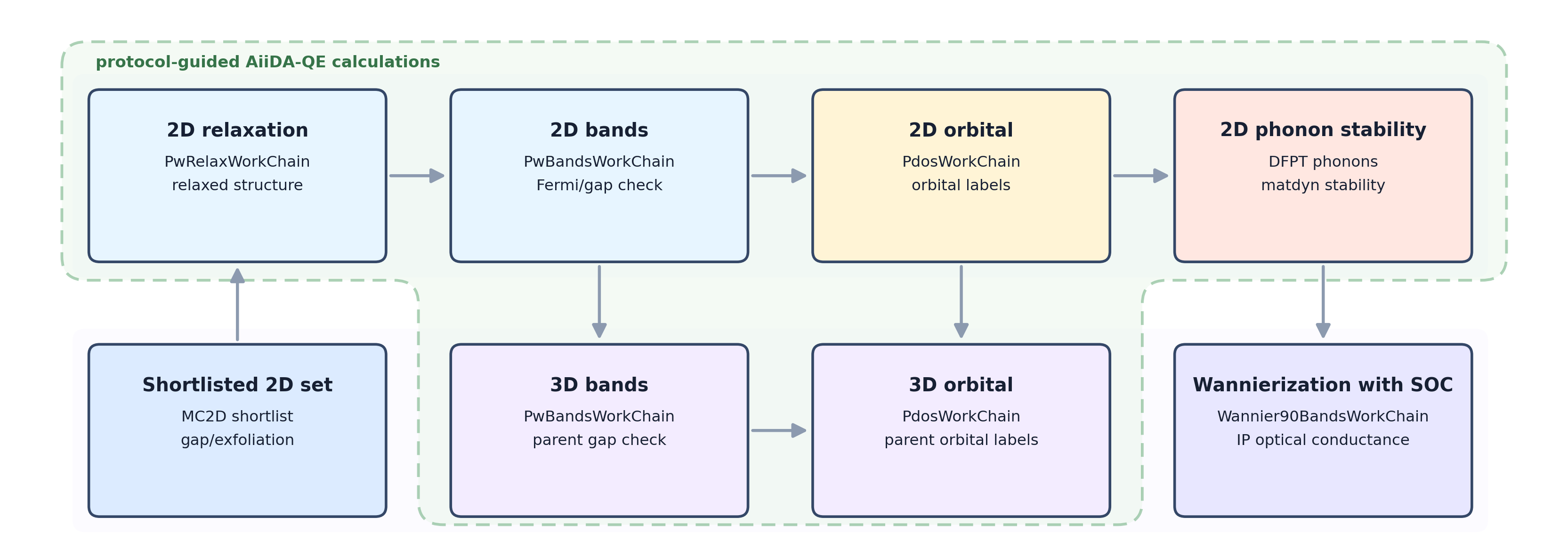}
\caption{Calculation protocol for the monolayers and their bulk parents. The steps are relaxation, bands with the Fermi-level check, orbital-resolved densities of states, and DFPT phonons for the monolayers, bands and orbital projections for the parents, and the spin--orbit-coupled Wannierization and independent-particle optics for the optical set.}
\label{fig:protocol}
\end{figure}

Supplementary Fig.~\ref{fig:protocol} summarizes the calculation protocol behind the screening stages. We use the PBEsol functional with the SSSP~1.3 PBEsol efficiency pseudopotentials for the scalar-relativistic calculations.
Sixteen candidates of the electronic screening are not in the calculated set. For three of them a calculation did not converge: the monolayer bands of \ce{CoBrO}, the relaxation of \ce{SnPS3}, and the bulk-parent bands of \ce{YbHBr}. Thirteen were not computed: the seven lanthanide compounds \ce{Ce(HPO3)2}, \ce{LaI3}, \ce{LuSI}, \ce{LuSeI}, \ce{LuSBr}, \ce{LuBr3}, and \ce{LuCl3};
and the already experimentally realized monolayers \ce{CuI} and fluorographene \ce{CF}; and \ce{GeP}, \ce{AsI3}, \ce{YCl3}, and \ce{AlCl3}.

\paragraph{Fermi-level check.}
The Fermi-level check addresses two problems. Cold smearing can have a nonmonotonic occupation function, and the chemical potential can become non-unique in a narrow-gap semiconductor.\cite{SI:DosSantosMarzari2023} We therefore determine the valence-band maximum (VBM) and the conduction-band minimum (CBM) of every self-consistent calculation from the eigenvalues and the electron count and accept it only when the reported Fermi level lies between them; otherwise the calculation is repeated with a denser $k$-point spacing of at most 0.1~\AA$^{-1}$ and a smaller smearing: 0.0125~Ry in the first repetition, against 0.02~Ry initially, and half the previous value in each further one, down to 0.001~Ry.
The self-consistent calculation is repeated because a shift of the energy reference alone cannot correspondingly change the density or the eigenvalue spectrum.
Of the 300 scalar-relativistic band calculations (155 monolayers and 145 bulk parents, which include materials of an earlier selection outside the 132), 70 needed a reduced smearing. In 55 of them the Fermi-level solver failed at a smearing of 0.02~Ry, and 41 of these converged at the first reduced smearing of 0.0125~Ry. The other 15 had a misplaced Fermi level and converged at a smaller smearing, down to 0.001~Ry.
The Fermi-level check correctly placed the Fermi level inside the gap for all our monolayer semiconductors.

\paragraph{Phonon classification.}
The dynamical stability criterion, no branch of the interpolated DFPT dispersion below $-0.05$~THz, $-0.21$~meV, refers to the harmonic stability of the free-standing monolayer.
A persistent negative branch away from $\Gamma$, unlike the numerical softening of the flexural branch near $\Gamma$, marks the material as unstable. The phonon dispersions of the 119 monolayers with converged DFPT runs are part of the data release\cite{SI:LiuMarzari2026MCA}.

\paragraph{Prototype selection.}
\label{sec:legacy-structural-screening}
This paragraph expands the prototype filter of the main text. The filter removes structures that are unlikely to be experimentally accessible or dynamically stable: we retained the most common prototypes of MC2D, those whose members with MC2D phonon data are mostly dynamically stable, those with an experimentally realized monolayer member, and a few further prototypes that we judged promising for synthesis. The 92 selected prototypes, detailed in the Materials Cloud Archive\cite{SI:LiuMarzari2026MCA}, contain the 469 monolayers that pass the filter.

\section{Fully relativistic calculations}
\label{sec:soc-stage}

The fully relativistic calculation uses PBE with the PseudoDojo~0.4 fully relativistic pseudopotentials, supplemented for La and Yb as described below.
The Wannier projections are external atomic orbitals for each element, matched to the pseudopotentials. Hydrogenic orbitals supplement the pseudo-atomic ones when the pseudo-atomic orbitals of an element do not span the low-energy empty states.
Between the scalar-relativistic stage and the fully relativistic path, the gap class (direct, D; quasi-direct, QD; indirect, I) is unchanged for 36 of the 55 materials; the 19 changes are twelve QD$\to$D, three D$\to$QD, and four QD$\to$I.
The residual between the fully relativistic path gap and the Wannier full-zone gap is within 1~meV for 45 materials and within 5~meV for 54, with a mean absolute value of 0.90~meV; the exception is \ce{Y2Br3} (22~meV), whose band extremum lies off the high-symmetry path.
The path and full-zone classes agree for 51 of the 55 materials; \ce{Y2Br3} moves from indirect to quasi-direct, \ce{PbTe} and \ce{PtI2} from direct to quasi-direct, and \ce{CdIBr} from quasi-direct to direct.
All optical results come from the fully relativistic Wannier models; the gaps at the three stages are listed per material in the data release\cite{SI:LiuMarzari2026MCA}.

\paragraph{Interpolation accuracy.}
For each material we compare the Wannier-interpolated and Quantum ESPRESSO (QE) bands at the same $\mathbf k$ points of the path, aligned at the CBM, from 2~eV below the VBM to 2~eV above the CBM, through the band-wise mean absolute error
\begin{equation}
\mathrm{MAE}_{\rm bands}=
\frac{1}{N_{k}N_b}\sum_{\mathbf k,n}
\left|\varepsilon^{W}_{n\mathbf k}-\varepsilon^{\rm QE}_{n\mathbf k}\right|,
\end{equation}
which is a few meV for most materials: over the 55 materials its median is 1.1~meV and its range 0.07--19~meV (the band comparisons along the path are in the data release\cite{SI:LiuMarzari2026MCA}). The residual between the path and full-zone gaps is therefore a sampling effect rather than an interpolation error. Low band-energy errors do not by themselves validate the optical matrix elements.

\paragraph{Fully relativistic La pseudopotential.}
The PseudoDojo table contains no lanthanides, so for \ce{LaIO} and \ce{La2GeI2} we combine the PseudoDojo~0.4 fully relativistic set with the SG15 fully relativistic La pseudopotential\cite{SI:SchlipfGygi2015SG15} ($5s$, $5p$, $5d$, and $6s$ in valence) at an 84/336-Ry cutoff, with external La projectors built from atomic orbitals for the Wannierization. The SOC gaps, 3.00~eV for \ce{LaIO} and 0.31~eV (indirect, $\Gamma\to$M) for \ce{La2GeI2}, lie 0.37~eV below and 0.07~eV above the scalar-relativistic screening values, and the Wannier bands reproduce the QE bands to 0.3 and 1.9~meV. PBE places the La $4f$ bands of \ce{LaIO} at the conduction-band edge, 3.0--4.2~eV above the valence-band maximum.
\ce{La2GeI2} has the brightest IP edge of the set (Supplementary Table~\ref{tab:all49}), but its SOC gap is indirect by 73~meV.

\paragraph{Fully relativistic Yb pseudopotential.}
The PseudoDojo and SG15 fully relativistic tables\cite{SI:vanSetten2018,SI:SchlipfGygi2015SG15} contain no Yb, so for \ce{YbI2} and \ce{YbIF} we generated one with ONCVPSP\cite{SI:Hamann2013} with the $4f$ shell in the valence; the pseudopotential, its generation input, and the validation below are part of the data release\cite{SI:LiuMarzari2026MCA}. For \ce{YbI2} the PBE gap is 0.457~eV with SOC and 0.943~eV with the scalar-relativistic version, against 0.390 and 0.916~eV in all-electron calculations;\cite{SI:Guo2018YbI2} the $4f$ spin--orbit splitting agrees within 6~meV, and the larger deviation with SOC is mainly a transferability error of the pseudopotential. In both compounds the VBM is a flat Yb-$4f$ band, which PBE places too high (PBE$+U$ gives a 1.94-eV SOC gap for \ce{YbI2}).\cite{SI:Guo2018YbI2}

\section{Indirect-to-direct crossover from bulk to monolayer}
\label{sec:terhcl}

This section gives the data behind the bulk--monolayer crossover remarks of the main-text Discussion. Of the 132 bulk--monolayer pairs, 19 change from an indirect parent to a direct monolayer, three of them in the optical set (\ce{TeRhCl}, \ce{Nb(SeCl)2}, and \ce{YBr3}); the bands of all pairs are part of the data release\cite{SI:LiuMarzari2026MCA}. Supplementary Table~\ref{tab:crossovers} lists representative pairs, including the examples discussed in the main text.

\begin{table}[htbp]
\centering\small
\caption{Representative scalar-relativistic bulk--monolayer pairs. D, QD, and I denote the scalar-relativistic direct, quasi-direct, and indirect classifications, and $E_{\rm exf}$ is the DF2-C09 exfoliation (binding) energy from MC2D. A dagger marks a monolayer that is bright and quasi-direct in the final SOC full-Brillouin-zone optical analysis: \ce{YBr3} is direct at this level but becomes quasi-direct after the SOC full-zone refinement, and \ce{InSiTe3}, quasi-direct here, becomes indirect (main text).}
\label{tab:crossovers}
\begin{tabular}{lrrrrc}
\toprule
Material (MC2D) & $E_g^{3D}$ & $E_g^{2D}$ & $\Delta E_g$ & $E_{\rm exf}$ & $3D\to2D$\\
 & (eV) & (eV) & (eV) & (meV/\AA$^2$) & \\
\midrule
\ce{TeRhCl} (122) & 0.45 & 1.07 & 0.62 & 19.2 & I$\to$D\\
\ce{Nb(SeCl)2} (479) & 0.83 & 1.04 & 0.22 & 13.6 & I$\to$D\\
\ce{YBr3}$^{\dagger}$ (2060) & 3.68 & 4.13 & 0.45 & 5.5 & I$\to$D\\
\ce{InSiTe3} (303) & 0.10 & 0.85 & 0.75 & 18.5 & I$\to$QD\\
\ce{MoS2} (204) & 0.84 & 1.82 & 0.98 & 21.6 & I$\to$D\\
\ce{HfS3} (697) & 0.93 & 1.03 & 0.10 & 19.5 & I$\to$QD\\
\ce{K2MgH4} (1575) & 3.49 & 2.93 & $-0.56$ & 21.9 & I$\to$QD\\
\ce{TlPt2Se3} (1176) & 0 & 1.34 & 1.34 & 29.1 & metal$\to$QD\\
\bottomrule
\end{tabular}
\end{table}

\begin{figure}[htbp]
  \centering
  \includegraphics[width=\linewidth]{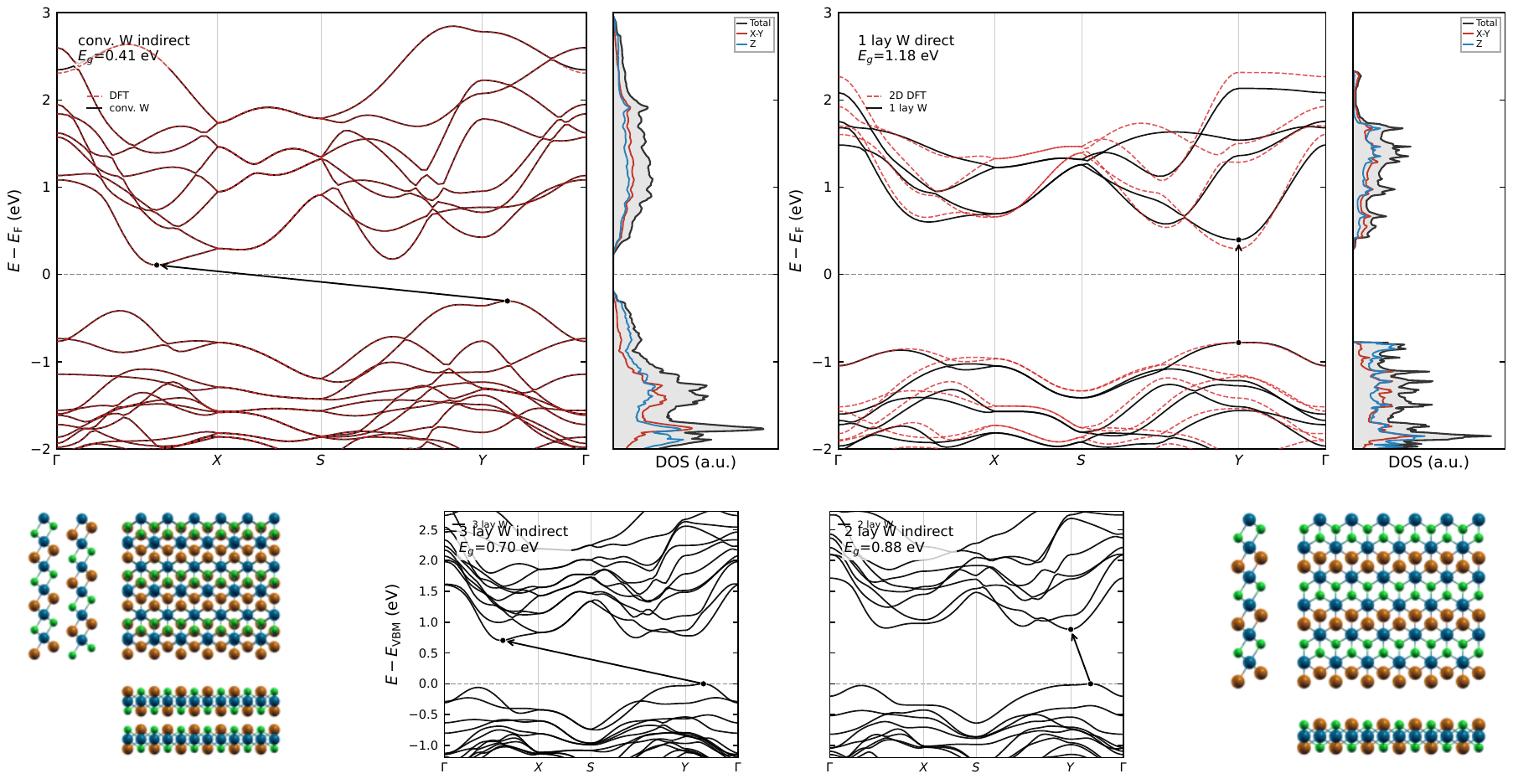}
  \caption{Layer-dependent indirect-to-direct gap crossover in \ce{TeRhCl} (mc2d-122). The upper panels compare DFT and Wannier-interpolated bands for the conventional-cell bulk and the monolayer along the same two-dimensional high-symmetry path; the bulk unit cell contains two monolayers. Black solid curves are Wannier bands, red dashed curves DFT bands. Adjacent projected densities of states show the total, in-plane-orbital, and out-of-plane-orbital contributions near the band edges. The lower middle panels show the two- and three-layer Wannier bands obtained by cutting the interlayer hoppings of the bulk Wannier Hamiltonian, along the same path. Arrows mark the valence and conduction band extrema. The scalar-relativistic gap grows from 0.45~eV in the indirect bulk to 1.07~eV in the direct monolayer; the two- and three-layer slabs remain indirect, with the CBM shifting from along $\Gamma$--X to near Y, and the one-layer cut becomes direct.}
  \label{fig:terhcl-crossover}
\end{figure}

\paragraph{Bulk-derived Wannier model of \ce{TeRhCl}.}
The primitive-to-conventional cell transformation of the \ce{TeRhCl} model, in a row-vector convention, is
\begin{equation}
T=\begin{pmatrix}1&-1&0\\0&0&1\\1&1&0\end{pmatrix},\qquad
A_{\rm conv}=T A_{\rm prim},\qquad
\mathbf R_{\rm conv}=\mathbf R_{\rm prim}T^{-1}.
\end{equation}
The conventional model contains two layers and 56 Wannier functions, the single-layer slab 28, and it reproduces the primitive-cell band spectrum. A slab retains the hoppings between the selected layers and removes those that cross the exposed boundaries; the leading interlayer channels are Cl-$s$--Te-$p_y$, Te-$p_z$--Te-$p_z$, and Cl-$s$--Te-$p_x$ in the projector basis of the Wannierization. The extrema and the directness offset of each slab are determined over the full two-dimensional zone. The one-layer cut is direct, whereas the two- and three-layer slabs stay indirect (Supplementary Fig.~\ref{fig:terhcl-crossover}). The model has no monolayer relaxation and no self-consistent charge redistribution, so it tests only whether removing the interlayer terms from the frozen bulk-derived model is sufficient for the crossover.

\paragraph{Band-edge orbital character.}
The quasi-direct-gap monolayers have more $d$ character at the band edges than the direct-gap ones, whose conduction-band minima carry more $s$ weight instead (Supplementary Table~\ref{tab:quasidirectdorbitals}). Flat $d$-derived edge bands have small group velocities and narrow widths, which makes a quasi-direct gap more likely.
The per-material orbital projection calculations are in the data release\cite{SI:LiuMarzari2026MCA}.

\begin{table}[htbp]
\centering\small
\caption{Band-edge orbital weights of the direct and quasi-direct monolayers. Mean and median weights (percent of the total projected weight) of the calculated monolayers at the scalar-relativistic stage, grouped by their scalar-relativistic gap classification: the $d$ weight of both edges and the $s$ weight of the conduction-band minimum; the remainder is mostly $p$. Orbital projections are available for 127 of the 132 monolayers, 71 classified as direct and 56 as quasi-direct by the directness offset; each material contributes equally.}
\label{tab:quasidirectdorbitals}
\begin{tabular}{llrrrr}
\toprule
 & & \multicolumn{2}{c}{Direct (\%)} & \multicolumn{2}{c}{Quasi-direct (\%)}\\
\cmidrule(lr){3-4}\cmidrule(lr){5-6}
Band edge & Orbital & Mean & Median & Mean & Median\\
\midrule
VBM & $d$ & 17.5 & 2.3 & 25.8 & 12.4\\
CBM & $s$ & 35.3 & 23.2 & 19.2 & 8.9\\
 & $d$ & 25.9 & 0.4 & 33.8 & 33.3\\
\bottomrule
\end{tabular}
\end{table}

\section{Derivation of the quantum metric, the sheet conductance, and the window averages}
\label{sec:derivation}
\label{sec:window}

We begin with the normalized cell-periodic Bloch spinors and the connection $\mathcal A_{mn}^{\alpha}=i\langle u_m|\partial_{k_\alpha}u_n\rangle$. For a nondegenerate band, the quantum geometric tensor reads:
\begin{equation}
\mathcal Q^{n}_{\alpha\beta}
=\langle\partial_{k_\alpha}u_n|(1-|u_n\rangle\langle u_n|)|\partial_{k_\beta}u_n\rangle
=\sum_{m\ne n}\mathcal A^{\alpha}_{nm}\mathcal A^{\beta}_{mn}
=g^{n}_{\alpha\beta}-\frac{i}{2}\Omega^{n}_{\alpha\beta},
\end{equation}
where the first term is the quantum metric, which is real, and the second, which is imaginary, contains the Berry curvature.
For an insulating occupied subspace with projector $P$, the real metric relevant to the occupied-to-empty sum is
\begin{equation}
g^{\rm occ}_{\alpha\beta}
=\frac12\operatorname{Re}\operatorname{Tr}
\left[(\partial_{k_\alpha}P)(\partial_{k_\beta}P)\right]
=\operatorname{Re}\sum_{v\in\rm occ,c\in\rm emp}
\mathcal A^{\alpha}_{vc}\mathcal A^{\beta}_{cv}.
\end{equation}
This expression is invariant under rotations within the occupied or the empty subspace.

The Kubo sum that we evaluate for the Hermitian (absorptive) part of the conductivity reads, for an in-plane unit polarization $\hat{\mathbf e}$ and after multiplication by $L_\perp$,
\begin{align}
\operatorname{Re}G_{\hat{\mathbf e}}(E)&=\frac{\pi e^2}{\hbar N_kA_{\rm cell}}\sum_{\mathbf kvc}(f_v-f_c)\,\Delta_{cv}(\mathbf k)\,g_{\hat{\mathbf e}}^{vc}(\mathbf k)\delta_\eta[E-\Delta_{cv}(\mathbf k)],\nonumber\\
\delta_\eta(x)&=\frac{e^{-x^2/\eta^2}}{\eta\sqrt\pi},
\label{eq:kubo-sum}
\end{align}
with the valence bands filled and the conduction bands empty ($f_v-f_c=1$), conduction bands restricted to $\varepsilon\le E_{\rm CBM}+4$~eV, uniform weights $1/N_k$ on the full-zone mesh, and $\eta=10$~meV (full width at half maximum $2\sqrt{\ln2}\,\eta=16.7$~meV).
This is the main-text Equation~(1) with $\delta_\eta$ in place of $\delta$.
The clean window sums below are the $\eta\to0$ limit. The sheet conductance is $G=L_\perp\sigma$, with $\sigma$ the conductivity of the slab cell of height $L_\perp$.
The broadened joint density of states (JDOS) is $J(E)$ of the main text with $\delta_\eta$ in place of $\delta$.
The interband Berry connection that enters Supplementary Equation~\eqref{eq:kubo-sum} is obtained in the Hamiltonian gauge from the Wannier Hamiltonian and position matrices,
\begin{equation}
\mathcal A^{\alpha}_{vc}(\mathbf k)=
\left(U^\dagger A_W^{\alpha} U\right)_{vc}
+\frac{i\left(U^\dagger\partial_{k_\alpha}H_W U\right)_{vc}}
{\varepsilon_{c\mathbf k}-\varepsilon_{v\mathbf k}},
\label{eq:swm-direct-qg}
\end{equation}
where $H_W(\mathbf k)$ and $A_W^{\alpha}(\mathbf k)$ are the Hamiltonian and position matrices in the Wannier gauge, Fourier-interpolated to $\mathbf k$, and the columns of $U(\mathbf k)$ are the eigenvectors of $H_W(\mathbf k)$.

We write $G_x$ and $G_y$ for $G_{\hat{\mathbf e}}$ with $\hat{\mathbf e}$ along $x$ and $y$, $g_\parallel^{vc}=|\mathcal A^x_{cv}|^2+|\mathcal A^y_{cv}|^2$ as in the main text, and $\sum^{(\Delta)}_{\mathbf kvc}$ for the sum over the transitions of the edge window, $E_g^{\rm dir}\le\Delta_{cv}(\mathbf k)\le E_g^{\rm dir}+\Delta$.
Note that the $(N_kA_{\rm cell})^{-1}\sum_{\mathbf k}$ stands for the Brillouin-zone integral $\int_{\rm BZ}\dd^2k/(2\pi)^2$.
For $\eta\to0$ the window integrals that define the edge factors of the main text become the sums
\begin{align}
\overline J_\Delta&=\frac{1}{\Delta\,N_kA_{\rm cell}}\sum^{(\Delta)}_{\mathbf kvc}(f_v-f_c),\qquad
\langle g_\parallel\rangle_{\Delta}=
\frac{\sum^{(\Delta)}_{\mathbf kvc}(f_v-f_c)\,g_\parallel^{vc}(\mathbf k)}{\sum^{(\Delta)}_{\mathbf kvc}(f_v-f_c)},\nonumber\\
\overline E_{\Delta}&=
\frac{\sum^{(\Delta)}_{\mathbf kvc}(f_v-f_c)\,\Delta_{cv}(\mathbf k)\,g_\parallel^{vc}(\mathbf k)}{\sum^{(\Delta)}_{\mathbf kvc}(f_v-f_c)\,g_\parallel^{vc}(\mathbf k)},
\label{eq:window-factors}
\end{align}
and the window average of the unbroadened response is exactly
\begin{equation}
\Gbar_\Delta=\frac{1}{2\Delta}\int_{E_g^{\rm dir}}^{E_g^{\rm dir}+\Delta}\operatorname{Re}[G_x(E)+G_y(E)]\,\dd E
=\frac{\pi e^2}{2\hbar}\,
\overline E_{\Delta}\,\overline J_\Delta\,\langle g_\parallel\rangle_{\Delta},
\label{eq:finiteexact}
\end{equation}
which is the average over the two in-plane directions.

\paragraph{Broadening and window boundaries.}
With the Gaussian $\delta_\eta$ of Supplementary Equation~\eqref{eq:kubo-sum}, a transition enters the window average with the weight $\int\delta_\eta[E-\Delta_{cv}(\mathbf k)]\,\dd E$ taken over the window, which lies between zero and one. Transitions just outside the window contribute through their tails, and transitions near its boundary lose weight. Replacing $\Delta_{cv}$ by $E$ is exact only for the unbroadened $\delta$, so Supplementary Equation~\eqref{eq:finiteexact} holds for the clean window sums and only approximately for the broadened spectra ($\eta=10$~meV). The window average of the broadened JDOS lies below the clean count $\overline J_\Delta$, by about 2\% for the 0.10-eV window and 0.2\% for the 0.50-eV window (medians over the 55 materials).

\section{Coarea form of the JDOS}
\label{sec:jdos}

Here we write the JDOS in its coarea form, which shows why nearly parallel valence and conduction bands give a large JDOS.
For a regular isoenergy contour, the coarea formula gives
\begin{equation}\label{eq:si-coarea}
J(E)=\frac{1}{(2\pi)^2}\sum_{vc}
\oint_{\Delta_{cv}=E}\frac{\dd\ell}{|\nabla_{\mathbf k}\Delta_{cv}|}.
\end{equation}
Since $\nabla_{\mathbf k}\Delta_{cv}=\hbar(\mathbf v_c-\mathbf v_v)$, nearly parallel valence and conduction dispersions enhance the JDOS;\cite{SI:Carvalho2013} at singular critical energies the contour expression is a limiting distribution, regularized by the finite broadening or window of the calculation.
The group and interband velocities are the diagonal and off-diagonal matrix elements of $\hat v_\alpha=\hbar^{-1}\partial_{k_\alpha}H(\mathbf k)$ in the Bloch basis: $v_{n}^{\mathrm g,\alpha}=\hbar^{-1}\partial_{k_\alpha}E_n$ describes the dispersion of band $n$, and $v_{cv}^{\alpha}=\langle u_c|\hat v_\alpha|u_v\rangle=i\Delta_{cv}\mathcal A_{cv}^{\alpha}/\hbar$ the optical coupling of the pair. Reformulating the absorptive sheet conductance on the resonant manifold $\Delta_{cv}(\mathbf k)=E$ with Supplementary Equation~\eqref{eq:si-coarea} in terms of these two velocities gives
\begin{equation}
\operatorname{Re}G_{\alpha}(E)
\propto
\frac{1}{E}
\sum_{vc}
\oint_{\Delta_{cv}=E}
\dd\ell\,
\frac{|v_{cv}^{\alpha}(\mathbf k)|^2}
{|\mathbf v_c^{\rm g}(\mathbf k)-\mathbf v_v^{\rm g}(\mathbf k)|}.
\label{eq:two-velocity-contour}
\end{equation}
The numerator is the interband velocity, which sets how strongly light drives the transition; the denominator is the relative group velocity, which sets how fast the transition energy detunes with momentum and is small for nested bands.

\section{Optical descriptors of the 55 monolayers}
\label{sec:numbers}

This section tabulates the values summarized in the main text and in the Discussion. Supplementary Table~\ref{tab:all49} lists, for every material of the optical set, the SOC gap classification, the fundamental and minimum direct gaps, the mean in-plane sheet conductance over the first 0.10~eV above $E_g^{\rm dir}$, the clean JDOS $\overline J_\Delta$, the quantum metric $\langle g_\parallel\rangle_{\Delta}$, and the polarization contrast $P_{100}$ ($P_\Delta$ of \ref{sec:polarization} for $\Delta=100$~meV); the IP classes and the set medians that normalize $j$ and $m$ are defined in the main text. The window-averaged tensors are in the data release\cite{SI:LiuMarzari2026MCA}.

{\scriptsize\setlength{\tabcolsep}{2.6pt}
\begin{longtable}{llcrrrrrr}
\caption{Optical descriptors of the 55 monolayers of the optical set for the 0.10-eV window above $E_g^{\rm dir}$, ordered by decreasing $\langle g_\parallel\rangle$. MC2D is the database identifier and Type the SOC gap class of the full Brillouin zone (D, direct; QD, quasi-direct; I, indirect), which follows the unrounded directness offset: \ce{PbTe} and \ce{PtI2} (1.0 and 1.1~meV) are quasi-direct, \ce{NbI2O} and \ce{IrCl3} (0.5 and 0.7~meV) direct. Gaps in eV, $\Gbar$ in $\mu$S, $\overline J_\Delta$ in eV$^{-1}$\AA$^{-2}$, and $\langle g_\parallel\rangle$ in \AA$^2$; $P_{100}$ is dimensionless.}\label{tab:all49}\\
\toprule
Material & MC2D & Type & $E_g^{\rm fund}$ & $E_g^{\rm dir}$ & $\Gbar$ & $\overline J_\Delta$ & $\langle g_\parallel\rangle$ & $P_{100}$\\
\midrule\endfirsthead
\toprule
Material & MC2D & Type & $E_g^{\rm fund}$ & $E_g^{\rm dir}$ & $\Gbar$ & $\overline J_\Delta$ & $\langle g_\parallel\rangle$ & $P_{100}$\\
\midrule\endhead
\midrule\endfoot
\bottomrule\endlastfoot
\ce{KCdAs} & 2362 & D & 0.137 & 0.137 & 35.70 & 0.0037 & 144.9044 & 0.003\\
\ce{La2GeI2} & 157 & I & 0.312 & 0.385 & 234.71 & 0.0703 & 21.0682 & 0.000\\
\ce{Tl2O} & 219 & D & 0.888 & 0.888 & 217.17 & 0.0367 & 16.8346 & 0.001\\
\ce{TiBrN} & 58 & D & 0.624 & 0.624 & 37.07 & 0.0101 & 15.0792 & 0.992\\
\ce{TiNCl} & 114 & D & 0.625 & 0.625 & 36.03 & 0.0102 & 14.2643 & 0.993\\
\ce{PbTe} & 224 & QD & 1.078 & 1.079 & 39.64 & 0.0069 & 13.7852 & 0.001\\
\ce{ZrNCl} & 2546 & D & 1.847 & 1.847 & 30.66 & 0.0168 & 2.5921 & 0.996\\
\ce{ZrBrN} & 61 & D & 1.812 & 1.812 & 29.22 & 0.0169 & 2.5399 & 0.997\\
\ce{HfBrN} & 53 & D & 2.184 & 2.184 & 29.12 & 0.0152 & 2.2915 & 0.980\\
\ce{HgI2} & 174 & D & 1.536 & 1.536 & 25.73 & 0.0254 & 1.7138 & 0.000\\
\ce{Mg2Al2Se5} & 1469 & D & 1.122 & 1.122 & 5.45 & 0.0105 & 1.2291 & 0.005\\
\ce{InTeI} & 510 & D & 1.744 & 1.744 & 50.33 & 0.0627 & 1.1607 & 0.426\\
\ce{KPt2Se3} & 1230 & D & 1.128 & 1.128 & 40.24 & 0.0862 & 1.0559 & 0.001\\
\ce{Mg(AlSe2)2} & 433 & D & 1.077 & 1.077 & 4.69 & 0.0106 & 1.0493 & 0.002\\
\ce{MgBr2} & 36 & D & 4.601 & 4.601 & 33.14 & 0.0184 & 1.0086 & 0.002\\
\ce{CuBr} & 46 & D & 1.499 & 1.499 & 16.09 & 0.0341 & 0.8205 & 0.002\\
\ce{CdIBr} & 2344 & D & 2.174 & 2.174 & 11.29 & 0.0172 & 0.8138 & 0.004\\
\ce{Ta3TeI7} & 420 & QD & 0.654 & 0.658 & 110.97 & 0.5976 & 0.7068 & 0.025\\
\ce{Nb3SBr7} & 1712 & D & 0.802 & 0.802 & 121.23 & 0.5645 & 0.6711 & 0.015\\
\ce{NbI2O} & 1120 & D & 0.846 & 0.847 & 4.97 & 0.0245 & 0.6166 & 0.984\\
\ce{Ta3SeI7} & 491 & QD & 0.688 & 0.697 & 108.37 & 0.6604 & 0.5917 & 0.044\\
\ce{MgCl2} & 90 & D & 5.976 & 5.976 & 40.81 & 0.0335 & 0.5406 & 0.009\\
\ce{InSiTe3} & 303 & I & 0.670 & 0.869 & 17.08 & 0.1009 & 0.5265 & 0.009\\
\ce{YbI2} & 187 & QD & 0.456 & 0.482 & 35.44 & 0.3620 & 0.5006 & 0.002\\
\ce{TlPt2Se3} & 1176 & I & 1.186 & 1.253 & 40.54 & 0.1694 & 0.4743 & 0.001\\
\ce{InTeBr} & 995 & D & 1.962 & 1.962 & 10.54 & 0.0367 & 0.3820 & 0.117\\
\ce{SrBrF} & 50 & D & 5.120 & 5.120 & 25.23 & 0.0375 & 0.3498 & 0.006\\
\ce{InBr3} & 468 & D & 2.746 & 2.746 & 18.85 & 0.0516 & 0.3382 & 0.040\\
\ce{ScAg(PSe3)2} & 1247 & QD & 1.641 & 1.688 & 82.87 & 0.3724 & 0.3358 & 0.003\\
\ce{PtI2} & 735 & QD & 1.335 & 1.336 & 92.78 & 0.7716 & 0.2301 & 0.099\\
\ce{BaIF} & 2668 & D & 4.008 & 4.008 & 14.29 & 0.0432 & 0.2113 & 0.011\\
\ce{ScClO} & 1844 & QD & 4.246 & 4.253 & 11.44 & 0.0424 & 0.1687 & 0.993\\
\ce{CaO} & 2659 & D & 2.589 & 2.589 & 8.96 & 0.0581 & 0.1542 & 0.001\\
\ce{Nb(SeCl)2} & 479 & D & 1.070 & 1.070 & 8.18 & 0.1412 & 0.1343 & 0.979\\
\ce{ScAg(PS3)2} & 693 & QD & 2.045 & 2.060 & 50.34 & 0.4721 & 0.1318 & 0.005\\
\ce{IrI3} & 2112 & QD & 1.362 & 1.408 & 66.07 & 0.9292 & 0.1293 & 0.017\\
\ce{ScCl3} & 1409 & QD & 3.917 & 3.936 & 99.73 & 0.6227 & 0.1055 & 0.005\\
\ce{BaF2} & 2162 & D & 6.239 & 6.239 & 13.33 & 0.0565 & 0.1012 & 0.014\\
\ce{Y2Br3} & 1830 & QD & 0.655 & 0.711 & 6.89 & 0.2835 & 0.0820 & 0.386\\
\ce{InCl3} & 2321 & D & 3.747 & 3.747 & 8.41 & 0.0992 & 0.0555 & 0.046\\
\ce{YBr3} & 2060 & QD & 4.092 & 4.145 & 40.72 & 0.5318 & 0.0489 & 0.003\\
\ce{TeRhCl} & 122 & D & 1.087 & 1.087 & 0.74 & 0.0388 & 0.0420 & 0.976\\
\ce{YBrO} & 2385 & D & 4.556 & 4.556 & 2.20 & 0.0255 & 0.0413 & 0.005\\
\ce{IrCl3} & 1615 & D & 1.834 & 1.835 & 16.43 & 0.6625 & 0.0345 & 0.007\\
\ce{YbIF} & 1867 & QD & 0.433 & 0.453 & 0.69 & 0.1100 & 0.0325 & 0.137\\
\ce{ZnCl2} & 100 & D & 4.454 & 4.454 & 1.01 & 0.0410 & 0.0140 & 0.004\\
\ce{MgPSe3} & 906 & D & 2.025 & 2.025 & 0.30 & 0.0643 & 0.0058 & 0.010\\
\ce{K2MgH4} & 1575 & QD & 2.856 & 2.882 & 0.36 & 0.0649 & 0.0048 & 0.053\\
\ce{HfS3} & 697 & QD & 1.135 & 1.146 & 0.06 & 0.0332 & 0.0040 & 0.134\\
\ce{MgPS3} & 948 & D & 2.829 & 2.829 & 0.09 & 0.0462 & 0.0018 & 0.080\\
\ce{AuBr} & 11 & D & 1.989 & 1.989 & 0.05 & 0.0373 & 0.0017 & 0.905\\
\ce{InBrO} & 54 & D & 2.179 & 2.179 & 0.05 & 0.0220 & 0.0015 & 0.382\\
\ce{LaIO} & 190 & D & 3.001 & 3.001 & $4.4\times10^{-3}$ & 0.0283 & $1.3\times10^{-4}$ & 0.084\\
\ce{SrHBr} & 51 & QD & 4.351 & 4.359 & $2.9\times10^{-3}$ & 0.0468 & $3.8\times10^{-5}$ & 0.445\\
\ce{CaHBr} & 43 & QD & 4.211 & 4.223 & $6.3\times10^{-4}$ & 0.0586 & $6.9\times10^{-6}$ & 0.558\\
\end{longtable}}

\section{Statistics of the descriptor correlations}
\label{sec:statistics}

We use three statistics: the Spearman rank correlation $\rho$, the Pearson correlation of the decadic logarithms of positive observables, $r_{\log}$, and the Pearson correlation of the linear values, $r_{\rm lin}$.
The intervals with $\rho$ for the $GW$-BSE comparison are 95\% percentile intervals of a bootstrap that resamples the 23 materials with replacement (4000 resamples) and keeps the two field directions of \ce{TiNCl} and \ce{TeRhCl} together.
Supplementary Table~\ref{tab:bse-stats} compares the exciton weights of the 25 spectra with the $p$ components of the quantum metric over the 0.10- and 0.50-eV windows, with the JDOS, and with the Kubo edge conductance along the field, $\Gbar_p$, by all three statistics because they answer different questions: $\rho$ tests whether a descriptor ranks the materials correctly, $r_{\log}$ tests for a power law across the nearly six decades that the weights span, and $r_{\rm lin}$ is dominated by the few materials with the largest metric (\ce{KCdAs}, \ce{TiNCl}, \ce{La2GeI2}, \ce{Tl2O}, \ce{PbTe}) and tests whether the bright materials are proportional to each other. For the thermally accessible weight the metric has the highest correlation by all three measures. $\Gbar_p$ is the edge conductance of main-text Equation~(4) for the field direction $p$ of each spectrum (main-text Fig.~4c). It differs from the polarization average $\Gbar$ of Supplementary Table~\ref{tab:bse-results} by less than 10\% in 17 of the 25 spectra; at the anisotropic edges it is about twice $\Gbar$ (\ce{TiNCl}, \ce{ZrNCl}, and \ce{HfBrN} for $x$; \ce{TeRhCl} for $y$), 1.4 times $\Gbar$ (\ce{InTeI}), or less than 3\% of it (\ce{TiNCl} for $y$; \ce{NbI2O} and \ce{TeRhCl} for $x$).

\begin{table}[htbp]
\centering\scriptsize
\caption{Correlation between the exciton weights of Supplementary Table~\ref{tab:bse-results} and the Wannier descriptors over the 25 polarization-resolved spectra. $r_{\log}$: Pearson correlation of the decadic logarithms; $r_{\rm lin}$: Pearson correlation of the linear values; $\rho$: Spearman rank correlation, with its 95\% bootstrap interval over the 23 materials in square brackets.}
\label{tab:bse-stats}
\setlength{\tabcolsep}{4pt}
\resizebox{\linewidth}{!}{%
\begin{tabular}{llrrrr}
\toprule
Target & Statistic & $\langle g_{pp}\rangle_{\Delta}$ (0.10 eV) & $\langle g_{pp}\rangle$ (0.50 eV) & $\overline J_{0.10}$ & $\Gbar_{p}$ (Kubo, 0.10 eV)\\
\midrule
$\langle W\rangle_{300\,\mathrm K}$ & $r_{\log}$ & +0.85 & +0.78 & $-$0.38 & +0.67\\
 & $r_{\rm lin}$ & +0.84 & +0.97 & $-$0.26 & +0.31\\
 & $\rho$ & +0.90 & +0.83 & $-$0.46 & +0.44\\
 & 95\% interval & [+0.69, +0.97] & [+0.57, +0.95] & [$-$0.74, $-$0.12] & [$-$0.09, +0.78]\\
\addlinespace
$W_{\rm sb}$ & $r_{\log}$ & +0.70 & +0.79 & $-$0.19 & +0.62\\
 & $r_{\rm lin}$ & +0.27 & +0.47 & $-$0.21 & +0.79\\
 & $\rho$ & +0.82 & +0.76 & $-$0.19 & +0.60\\
 & 95\% interval & [+0.60, +0.93] & [+0.52, +0.89] & [$-$0.55, +0.22] & [+0.16, +0.82]\\
\addlinespace
\bottomrule
\end{tabular}}
\end{table}

\section{Computational settings of the independent-particle optics}
\label{sec:optical-settings}

All near-edge quantities are computed on a 0.01~\AA$^{-1}$ mesh, with a photon-energy step of 1.25~meV and an output range up to $E_g^{\rm dir}+0.50$~eV; the occupations, the broadening, and the upper-state cutoff are those given with Supplementary Equation~\eqref{eq:kubo-sum}.
On the 0.01~\AA$^{-1}$ mesh the transition energy of dispersive bands changes by tens of meV between neighboring $\mathbf k$ points, more than the 10-meV width, which could lead to sampling ripples in the spectrum.
We therefore evaluate the curves plotted in main-text Fig.~5 and in Supplementary Data~1 on a 0.0025~\AA$^{-1}$ mesh (four times denser in each in-plane direction) with the same Wannier models, position matrices, and width, by the direct transition sum of \ref{sec:derivation}. The edge-averaged $\Gbar_\Delta$ of the 0.10-eV window changes by at most 1.8\% (\ce{KCdAs}) between the two meshes, and by 0.7\% or less for all other materials.
We use the transpose-symmetric tensor $\mathbf G^{\mathrm S}=(\mathbf G+\mathbf G^{\mathsf T})/2$, whose real part controls absorption for real linear polarizations; in nonmagnetic reciprocal systems at zero field the optical-Hall contribution cancels upon Brillouin-zone integration.

\section{Broadband sheet conductance of the 55 monolayers}
\label{sec:broad}

This section describes the broad spectra in the data release\cite{SI:LiuMarzari2026MCA}. For all 55 materials and \ce{MoS2} we computed the polarization-averaged in-plane sheet conductance from zero to 3.5~eV above the minimum direct gap with the same Wannier models and upper-state cutoff as the near-edge analysis, a coarser full-zone mesh (target spacing 0.05~\AA$^{-1}$), a 5-meV photon-energy step, and a 100-meV Gaussian width. Two limits apply. The Wannier models are validated against the Quantum ESPRESSO bands from 2~eV below the VBM to 2~eV above the CBM (\ref{sec:soc-stage}), so the part of a spectrum more than about 2~eV above $E_g^{\rm dir}$ relies on interpolated states outside the validated window. The spectra are independent-particle spectra, without excitonic effects.
The near-edge ranking says little about the broadband absorption: \ce{MgPS3} and \ce{HfS3}, dark at the edge, reach 0.8 and 0.2~mS at 2~eV above their direct gaps (4.8 and 3.1~eV), and \ce{TeRhCl} reaches 0.4~mS at 2.5~eV, about 560 times its edge value. For a photovoltaic absorber the relevant figure is this spectrum weighted by the solar irradiance; the spectra are in the data release for that purpose.

\section{$GW$-BSE calculations}
\label{sec:bse}

\subsection{Exciton weight and the quantum metric}
\label{sec:bse-weight}

Starting from the BSE Hamiltonian, within the resonant BSE basis, we have\cite{SI:RohlfingLouie2000}
\begin{equation}
\sum_{v'c'\mathbf k'}H^{\rm BSE}_{vc\mathbf k,v'c'\mathbf k'}A^S_{v'c'\mathbf k'}
=E_S A^S_{vc\mathbf k},\qquad
D_S^{\hat{\mathbf e}}=\sum_{vc\mathbf k}A^S_{vc\mathbf k}\,
\hat{\mathbf e}\cdot\boldsymbol{\mathcal A}_{vc}(\mathbf k),\qquad \sum_{vc\mathbf k}|A^S_{vc\mathbf k}|^2=1,
\label{eq:bse-dipole}
\end{equation}
and the sheet polarizability for a field along $\hat{\mathbf e}$ is, in the length gauge,
\begin{equation}
\operatorname{Im}\alpha_{2D}(E)=\frac{\pi e^2}{N_kA_{\rm cell}}\sum_S\bigl|D_S^{\hat{\mathbf e}}\bigr|^2\,\delta(E-E_S),
\qquad
W_S\equiv\int_S\operatorname{Im}\alpha_{2D}\,dE=\frac{\pi e^2}{N_kA_{\rm cell}}\bigl|D_S^{\hat{\mathbf e}}\bigr|^2 .
\label{eq:bse-weight}
\end{equation}
Without the electron--hole interaction, the BSE Hamiltonian becomes diagonal, and each eigenstate $A^S_{vc\mathbf k}$ is simplified to a single vertical transition. The weight of the independent-particle spectrum in the edge window of width $\Delta$ is $\pi e^2\sum^{(\Delta)}_{\mathbf kvc}|\hat{\mathbf e}\cdot\boldsymbol{\mathcal A}_{vc}|^2/(N_kA_{\rm cell})=\pi e^2(N_kA_{\rm cell})^{-1}\sum^{(\Delta)}_{\mathbf kvc}g_{\hat{\mathbf e}}^{vc}$, the same sheet metric that enters $\Gbar_\Delta$ through Supplementary Equation~\eqref{eq:finiteexact}.

The exciton weight can be bounded by the quantum metric.
The squared amplitude in Supplementary Equation~\eqref{eq:bse-weight} contains cross terms between distinct electron--hole channels, so a single exciton weight is not a sum of transition metrics.
With $t=vc\mathbf k$, $d_t=\hat{\mathbf e}\cdot\boldsymbol{\mathcal A}_{vc}(\mathbf k)$, and $g_t=|d_t|^2$, the triangle inequality followed by the Cauchy--Schwarz inequality with the weights $|A^S_t|$ gives
\begin{equation}
\bigl|D_S^{\hat{\mathbf e}}\bigr|^2\le\Bigl(\sum_t|A^S_t|\,g_t^{1/2}\Bigr)^2\le\Bigl(\sum_t|A^S_t|\Bigr)\Bigl(\sum_t|A^S_t|\,g_t\Bigr).
\label{eq:cs}
\end{equation}
The first step is an equality when every amplitude is in phase with its dipole, the second when the metric is the same on all transitions that the exciton occupies.
We define $|\bar\phi_S(0)|^2=(\sum_t|A^S_t|)^2/(N_kA_{\rm cell})$, the probability density at zero electron--hole separation as if all amplitudes $A^S_t$ had the same phase, which is an upper limit of the actual $|\phi_S(0)|^2=|\sum_tA^S_t|^2/(N_kA_{\rm cell})$. This gives the corresponding squared exciton radius in reciprocal space, $\kappa_S^2=4\pi|\bar\phi_S(0)|^2$, and the metric seen by the exciton is $\langle g_{\hat{\mathbf e}}\rangle_S=\sum_t|A^S_t|\,g_t/\sum_t|A^S_t|$.
Supplementary Equations~\eqref{eq:bse-weight} and~\eqref{eq:cs} then give, without approximation,
\begin{equation}
W_S\le\pi e^2\,|\bar\phi_S(0)|^2\,\langle g_{\hat{\mathbf e}}\rangle_S=\frac{e^2}{4}\,\kappa_S^2\,\langle g_{\hat{\mathbf e}}\rangle_S .
\label{eq:bound}
\end{equation}
For an envelope spread evenly over $N_S$ transitions, $(\sum_t|A^S_t|)^2=N_S$ and Supplementary Equation~\eqref{eq:bound} becomes
\begin{equation}
W_S\le\frac{\pi e^2}{N_kA_{\rm cell}}\sum_{t\in S}g_t=\pi e^2\,\frac{N_S}{N_k}\,\frac{\langle g_{\hat{\mathbf e}}\rangle_S}{A_{\rm cell}},
\label{eq:bound-kappa}
\end{equation}
where, for the uniform envelope, $\langle g_{\hat{\mathbf e}}\rangle_S=N_S^{-1}\sum_{t\in S}g_t$ is applied.
For a single band pair whose envelope fills a disk around the band extremum, $N_S/N_k=\pi\kappa_S^2/A_{\rm BZ}=\kappa_S^2A_{\rm cell}/4\pi$, so that $\kappa_S$ is the radius of the disk; the single-band-pair limit of Supplementary Equation~\eqref{eq:bound}, the Elliott formula, is given in \ref{sec:bse-elliott}.

Two factors decide how close an exciton comes to its bound.
The ratio of the two sides of Supplementary Equation~\eqref{eq:bound} is the product of the phase alignment and the uniformity of the metric under the envelope,
\[
\eta_{\rm phase}=\frac{|D_S|^2}{\bigl(\sum_t|A^S_t|\,g_t^{1/2}\bigr)^2},\qquad
\eta_{\rm uni}=\frac{\bigl(\sum_t|A^S_t|\,g_t^{1/2}\bigr)^2}{\bigl(\sum_t|A^S_t|\bigr)\bigl(\sum_t|A^S_t|\,g_t\bigr)},
\]
each between 0 and 1. Written with the average $\langle\cdot\rangle_A$ over the transitions with the weights $|A^S_t|$, the uniformity is $\eta_{\rm uni}=\langle g^{1/2}\rangle_A^2/\langle g\rangle_A=1/(1+c_S^2)$, where $c_S$ is the coefficient of variation of the dipole moduli $g_t^{1/2}$ under the envelope.
Of the two factors, $\eta_{\rm uni}$ stays between 0.5 and 1 for the strongest bound excitons of the 25 spectra (\ref{sec:bse-bound}), because the dipole moduli vary little over the region covered by the exciton, whereas $\eta_{\rm phase}$ varies much more between the excitons, and it vanishes when the terms $A^S_td_t$ of opposite phase cancel in the sum.

\subsection{Dipole expansion at the band extremum and the window dependence of the metric}
\label{sec:bse-elliott}

When the dipole varies under the envelope, its expansion around the direct-gap extremum $\mathbf k_0$ decides which exciton of the series is bright. For one band pair we expand the dipole along the field,
\begin{equation}
d(\mathbf q)\equiv\hat{\mathbf e}\cdot\boldsymbol{\mathcal A}_{vc}(\mathbf k_0+\mathbf q)=d_0+\mathbf d_1\cdot\mathbf q+\tfrac12\,\mathbf q\cdot\mathsf d_2\cdot\mathbf q+\dots,\qquad g(\mathbf q)=|d(\mathbf q)|^2 .
\label{eq:dipole-expansion}
\end{equation}
For an exciton of this band pair centered at $\mathbf k_0$, Supplementary Equation~\eqref{eq:bse-dipole} with the expansion of Supplementary Equation~\eqref{eq:dipole-expansion} gives
\begin{equation}
D_S=\sum_{\mathbf q}A^{S}(\mathbf q)\,d(\mathbf q)=(N_kA_{\rm cell})^{1/2}\bigl[d_0\,\phi_S(0)-i\,\mathbf d_1\cdot\nabla\phi_S(0)+\dots\bigr],
\label{eq:elliott}
\end{equation}
where $\phi_S(\mathbf r)=(N_kA_{\rm cell})^{-1/2}\sum_{\mathbf q}A^S(\mathbf q)e^{i\mathbf q\cdot\mathbf r}$ is the envelope in the electron--hole separation. This is the two-dimensional version of Elliott's result for three-dimensional Wannier excitons, which uses the momentum matrix element.\cite{SI:Elliott1957,SI:Elliott1961Cu2O} Here, we use the interband Berry connection, which is related to the momentum matrix element by $\boldsymbol{\mathcal A}_{vc}=i\hbar\,\mathbf p_{vc}/(m_e\Delta_{cv})$.

For an allowed edge, $d_0\neq0$, only the constant term of the expansion contributes to the lowest exciton.
The lowest state of the Elliott model has a nodeless envelope that depends on $|\mathbf q|$ only, so that $\phi_{1s}(0)\neq0$ and $\nabla\phi_{1s}(0)=0$. The first-order term vanishes, so up to second-order corrections the exciton weight is $W_{1s}=\pi e^2|d_0|^2|\phi_{1s}(0)|^2$, which is the Elliott formula for an allowed Wannier exciton, with $|d_0|^2=\hbar^2|\hat{\mathbf e}\cdot\mathbf p_{vc}|^2/(m_e^2E_g^2)$.\cite{SI:Elliott1957,SI:ShinadaSugano1966} This is the case of equality in Supplementary Equation~\eqref{eq:bound}.
When $d_0=0$ this weight vanishes, and the weight goes to the $p$-like states, whose envelope has a finite gradient at the origin along $\mathbf d_1$, with $W_p=\pi e^2|\mathbf d_1\cdot\nabla\phi_p(0)|^2$. In the two-dimensional hydrogen model the $2p$ state is bound nine times more weakly than the $1s$ state, so the first bright level lies at a higher energy.\cite{SI:ShinadaSugano1966}

The energy window of the quantum metric selects excitons of different binding energies and orders, like the $1s$ and $2p$ excitons discussed above.
For the parabolic two-band model, with $\varepsilon=\Delta_{cv}(\mathbf k_0+\mathbf q)-E_g=\hbar^2q^2/2\mu$, the metric $g(\mathbf q)=|d(\mathbf q)|^2$ averaged over the direction of $\mathbf q$ is $a_n^2q^{2n}\propto\varepsilon^n$ when $n$ is the lowest non-vanishing order of $d(\mathbf q)$, with $a_0=|d_0|$ and $a_1^2=|\mathbf d_1|^2/2$. Its average over a band-edge window $\Delta$ then scales as $\Delta^n$ (main-text Equation~(8)), so the ratio of the edge metric over 0.10~eV to that over 0.50~eV is close to 1 for an allowed edge ($n=0$, $d_0\neq0$), $1/5$ for a first-order forbidden one ($n=1$, $d_0=0$), and $1/25$ or less beyond. A relatively small band-edge quantum metric, more precisely a ratio $\langle g\rangle_{0.10}/\langle g\rangle_{0.50}\ll1$, thus implies that the lowest exciton of that band pair is dark and that the first bright level is an excited state of a higher order and energy.

For real materials, the $GW$-BSE results support this rule derived from the two-band model. Five of the 25 spectra have $\langle g_{pp}\rangle_{0.10}/\langle g_{pp}\rangle_{0.50}<0.5$, \ce{LaIO} (0.001), \ce{TeRhCl} along $x$ (0.007) and along $y$ (0.41), \ce{NbI2O} (0.08), and \ce{TiNCl} along $y$ (0.10), and in all five the lowest level is dark and the first bright level lies 121--435~meV above it; the ratios of \ce{LaIO} and of \ce{TeRhCl} along $x$ are far below what a single power law gives, because more bands with a metric of the order of 0.1~\AA$^2$ enter the window between 0.10 and 0.20~eV and it is no longer a two-band effective model.
In the other 20 the ratio is between 1.2 and 5.5 and the thermally accessible excitons are normally bright: the first bright level lies within 65~meV of the lowest one, except in \ce{InTeI} (127~meV) and \ce{Nb3SBr7} (618~meV).

\subsection{Absolute exciton weights}
\label{sec:bse-thermal}
Yambo reports exciton strengths relative to the strongest state of each calculation. To obtain weights in absolute units we scale them by one factor per spectrum such that their Lorentzian sum with the damping of the run (30~meV) reproduces $\operatorname{Im}\alpha_{2D}(E)$, to within 0.5\% for all runs except \ce{KCdAs} (3\%). States within 0.5~meV are merged into levels of degeneracy $g_S$ and weight $W_S$, which enter the thermally accessible weight of main-text Equation~(5). The intrinsic radiative rate of a state of level $S$ is proportional to $E_SW_S/g_S$,\cite{SI:Palummo2015} so that, up to the slowly varying factor $E_S$, $\langle W\rangle_T$ is proportional to the radiative rate of a thermalized $\mathbf q=0$ population.

\subsection{Settings and results}
\label{sec:bse-tables}

\begin{figure}[htbp]
  \centering
  \includegraphics[width=\linewidth]{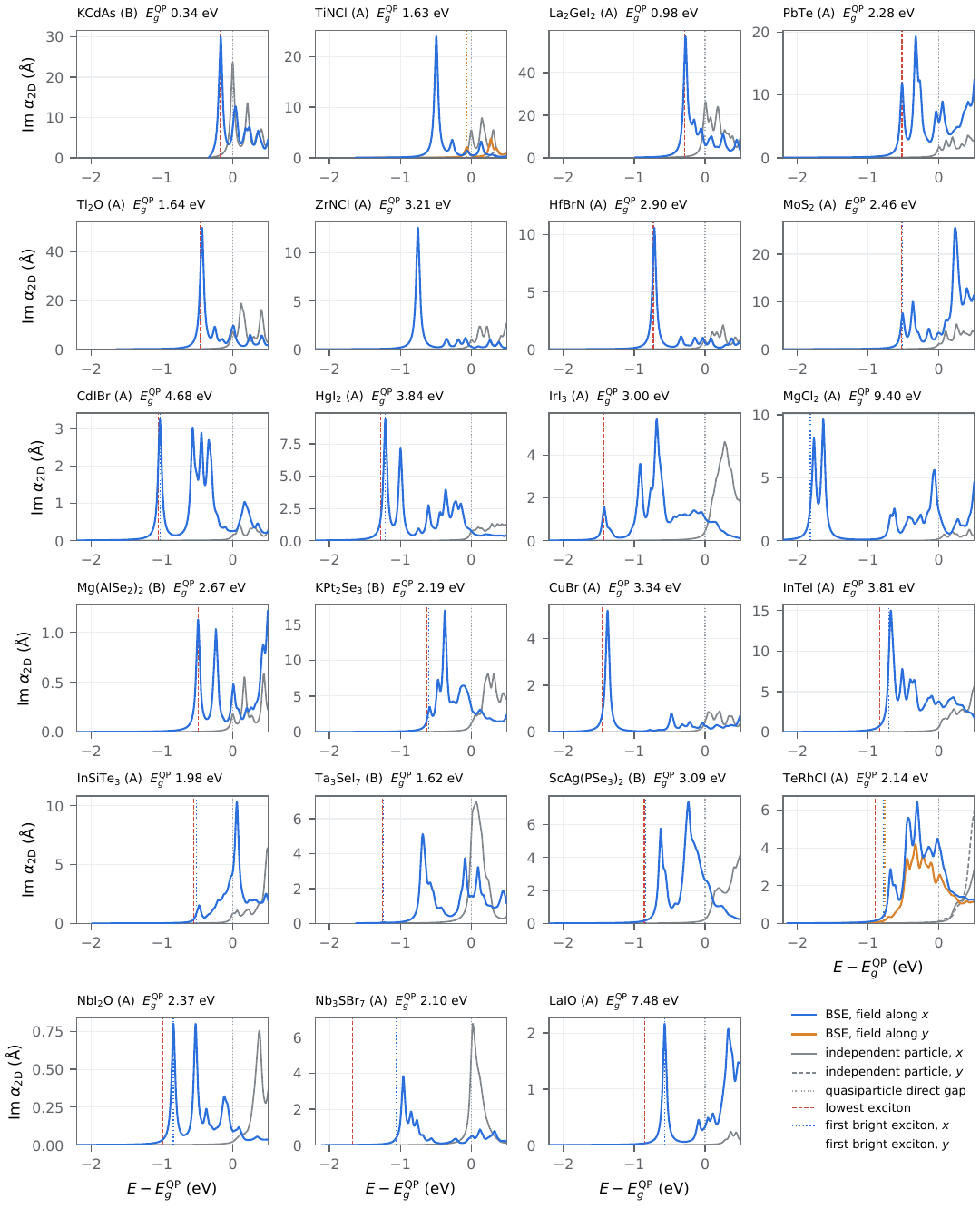}
  \caption{$GW$-BSE polarizability spectra of the 23 monolayers. Imaginary part of the two-dimensional polarizability, $\operatorname{Im}\alpha_{2D}(E)$ of Supplementary Equation~\eqref{eq:bse-weight}, for the 25 spectra of Supplementary Table~\ref{tab:bse-settings}, one panel per material, ordered by $\langle W\rangle_{300\,\mathrm K}$; \ce{TiNCl} and \ce{TeRhCl}, for which both field directions were computed, are placed by the larger of their two values. Blue: field along $x$; orange: field along $y$; gray: independent-particle spectra with the same quasiparticle energies (solid for $x$, dashed for $y$). The photon energy is measured from the quasiparticle direct gap (gray dotted line). The red dashed line marks the lowest exciton, and a dotted line in the color of the field direction marks the first bright exciton where it differs from the lowest. Lorentzian width 30~meV; the vertical scales differ between panels.}
  \label{fig:bse-alpha2d-all}
\end{figure}

Supplementary Table~\ref{tab:bse-settings} lists the 25 spin--orbit $GW$-BSE spectra used in the main text, one per material and field direction, with their pseudopotentials and settings. Every calculation starts from a PBE ground state and uses the full quasiparticle database and, where the choice exists, pseudopotentials that keep the shallow semicore shells in the valence (\ref{sec:bse-pseudo}). The quasiparticle energies use the random-integration method for the screened interaction, on $\Gamma$-centered meshes with a reciprocal spacing comparable to the $30\times30\times1$ mesh of \ce{MoS2}. These 25 calculations, with their $GW$ and Quantum ESPRESSO parents, are the $GW$-BSE part of the data release\cite{SI:LiuMarzari2026MCA}.
Supplementary Table~\ref{tab:bse-results} gives the low-energy excitons of the 25 spectra together with the Wannier descriptors they are compared with, and Supplementary Fig.~\ref{fig:bse-alpha2d-all} shows the spectra as $\operatorname{Im}\alpha_{2D}(E)$, whose integral over an exciton level is the weight $W_S$ of Supplementary Equation~\eqref{eq:bse-weight}. For the anisotropic materials the field direction matters, and each BSE calculation is compared with the $p$ component of the metric, $\langle g_{pp}\rangle=\langle g_\parallel\rangle\,G_p/(G_x+G_y)$, where $G_x$ and $G_y$ are the clean window conductances of \ref{sec:derivation}; through the transition-energy weights of the conductances, it differs from the window average of $g^{vc}_{pp}$ by a few percent at most.

{\scriptsize\setlength{\tabcolsep}{5pt}
\begin{longtable}{llclccccc}
\caption{Settings of the 25 $GW$-BSE calculations. One spin--orbit run per material and field direction, grouped by material. Common settings: a 100-Ry wave-function cutoff (114~Ry for the stringent \ce{InTeI} run, 120~Ry for \ce{CuBr}, 132~Ry for \ce{CdIBr}, and 144~Ry for \ce{HfBrN}), the slab Coulomb cutoff, a 40-Ry FFT grid, a 12-Ry cutoff and all listed bands in the static screening, 5 / 30~Ry for the screened / bare exchange of the BSE kernel, and the Tamm--Dancoff approximation. The exception is \ce{KCdAs}, whose quasiparticle energies include one $GW_0$ iteration and whose BSE keeps the resonant and coupling blocks, marked (c) in the BSE column. Pseudopotentials: family (SG15 fully relativistic ONCV; Dojo-std and Dojo-str, the PseudoDojo~0.4 fully relativistic standard and stringent sets) followed by the number of valence electrons of each element. $^\dagger$ The SG15 Se and As pseudopotentials keep the $3d$ shell in the core; its effect on the quasiparticle energies is not quantified (\ref{sec:bse-pseudo}). Field direction $p$ is the Cartesian in-plane axis of the applied field; the Yambo and Wannier cells share this frame, with lattice vector $\mathbf a$ along $x$. Gaps in eV.}\label{tab:bse-settings}\\
\toprule
Material & MC2D & $p$ & Pseudopotentials & $\mathbf k$ mesh & Bands & BSE v+c & $E_g^{\rm DFT}$ & $E_g^{\rm QP}$\\
\midrule\endfirsthead
\toprule
Material & MC2D & $p$ & Pseudopotentials & $\mathbf k$ mesh & Bands & BSE v+c & $E_g^{\rm DFT}$ & $E_g^{\rm QP}$\\
\midrule\endhead
\ce{CdIBr} & 2344 & $x$ & Dojo-str; Br17, Cd20, I17 & $24\times24$ & 500 & 4+4 & 2.16 & 4.68\\
\ce{CuBr} & 46 & $x$ & Dojo-str; Br17, Cu19 & $24\times24$ & 520 & 8+4 & 1.51 & 3.34\\
\ce{HfBrN} & 53 & $x$ & Dojo-str; Br17, Hf26, N5 & $24\times21$ & 550 & 2+2 & 2.14 & 2.90\\
\ce{HgI2} & 174 & $x$ & SG15; Hg20, I17 & $21\times21$ & 500 & 4+4 & 1.54 & 3.84\\
\ce{InSiTe3} & 303 & $x$ & Dojo-std; In13, Si4, Te16 & $14\times14$ & 600 & 4+4 & 0.87 & 1.98\\
\ce{InTeI} & 510 & $x$ & Dojo-str; I17, In21, Te24 & $9\times9$ & 700 & 8+8 & 1.75 & 3.81\\
\ce{IrI3} & 2112 & $x$ & SG15; I17, Ir17 & $15\times15$ & 600 & 6+8 & 1.42 & 3.00\\
\ce{KCdAs}$^\dagger$ & 2362 & $x$ & SG15; As5, Cd20, K9 & $30\times30$ & 600 & 2+2 (c) & 0.11 & 0.34\\
\ce{KPt2Se3}$^\dagger$ & 1230 & $x$ & SG15; K9, Pt18, Se6 & $14\times14$ & 600 & 8+6 & 1.13 & 2.19\\
\ce{La2GeI2} & 157 & $x$ & SG15; Ge14, I17, La11 & $24\times24$ & 600 & 4+4 & 0.38 & 0.98\\
\ce{LaIO} & 190 & $x$ & SG15; I17, La11, O6 & $22\times22$ & 600 & 6+8 & 2.99 & 7.48\\
\ce{Mg(AlSe2)2}$^\dagger$ & 433 & $x$ & SG15; Al11, Mg10, Se6 & $24\times24$ & 500 & 6+4 & 1.10 & 2.67\\
\ce{MgCl2} & 90 & $x$ & SG15; Cl7, Mg10 & $27\times27$ & 500 & 10+4 & 5.98 & 9.40\\
\ce{MoS2} & 204 & $x$ & SG15; Mo14, S6 & $30\times30$ & 800 & 4+4 & 1.60 & 2.46\\
\ce{Nb3SBr7} & 1712 & $x$ & Dojo-str; Br17, Nb13, S6 & $15\times15$ & 570 & 6+4 & 0.81 & 2.10\\
\ce{NbI2O} & 1120 & $x$ & SG15; I17, Nb13, O6 & $24\times12$ & 500 & 4+4 & 0.85 & 2.37\\
\ce{PbTe} & 224 & $x$ & SG15; Pb14, Te16 & $27\times27$ & 800 & 4+4 & 1.09 & 2.28\\
\ce{ScAg(PSe3)2}$^\dagger$ & 1247 & $x$ & SG15; Ag19, P5, Sc11, Se6 & $16\times16$ & 600 & 4+6 & 1.70 & 3.09\\
\ce{Ta3SeI7}$^\dagger$ & 491 & $x$ & SG15; I17, Se6, Ta27 & $15\times15$ & 600 & 6+4 & 0.67 & 1.62\\
\ce{TeRhCl} & 122 & $x$ & SG15; Cl7, Rh17, Te16 & $25\times14$ & 600 & 6+4 & 1.08 & 2.14\\
\ce{TeRhCl} & 122 & $y$ & SG15; Cl7, Rh17, Te16 & $25\times14$ & 600 & 6+4 & 1.08 & 2.14\\
\ce{TiNCl} & 114 & $x$ & SG15; Cl7, N5, Ti12 & $24\times21$ & 500 & 2+2 & 0.64 & 1.63\\
\ce{TiNCl} & 114 & $y$ & SG15; Cl7, N5, Ti12 & $24\times21$ & 500 & 2+2 & 0.64 & 1.63\\
\ce{Tl2O} & 219 & $x$ & SG15; O6, Tl13 & $30\times30$ & 800 & 2+2 & 0.88 & 1.64\\
\ce{ZrNCl} & 2546 & $x$ & SG15; Cl7, N5, Zr12 & $24\times20$ & 500 & 2+2 & 1.85 & 3.21\\
\bottomrule
\end{longtable}}

\begin{table}[htbp]
\centering\scriptsize
\caption{Low-energy excitons of the 25 $GW$-BSE spectra and the Wannier descriptors they are compared with. The spectra are those of Supplementary Table~\ref{tab:bse-settings}; rows are ordered by $\langle W\rangle_{300\,\mathrm K}$. $E_0$ and $W_0$: energy and weight of the lowest exciton level, with its intensity relative to the strongest exciton of the spectrum ($I_0^{\rm rel}$); $E_b$: binding energy of the lowest level; $E_{b1}$: energy of the first bright level, the lowest level with at least $10^{-3}$ of the strongest intensity; $\langle W\rangle_{300\,\mathrm K}$: Boltzmann-weighted per-state weight, main-text Equation~(5); $E_{\rm sb}$, $W_{\rm sb}$: strongest bound level below the quasiparticle gap. All weights in eV\,\AA{} for the field direction $p$. $\overline J_{0.10}$ (eV$^{-1}$\AA$^{-2}$) and $\Gbar$ ($\mu$S) are defined as in Supplementary Table~\ref{tab:all49}, which does not include \ce{MoS2}; $\langle g_{pp}\rangle_{\Delta}$ (\AA$^2$) is the $p$ component of the quantum metric over the 0.10-eV window. $P_{100}$ is the polarization contrast of the IP edge in the same window (\ref{sec:polarization}), and $E_{\rm exf}$ (meV/\AA$^2$) the DF2-C09 exfoliation energy of the layer in its bulk parent from the MC2D.}
\label{tab:bse-results}
\setlength{\tabcolsep}{2.5pt}
\resizebox{\linewidth}{!}{%
\begin{tabular}{llrrrrrrrrrrrrr}
\toprule
Material & $p$ & $E_0$ & $I_0^{\rm rel}$ & $W_0$ & $E_b$ & $E_{b1}$ & $\langle W\rangle_{300\,\mathrm K}$ & $E_{\rm sb}$ & $W_{\rm sb}$ & $\overline J_{0.10}$ & $\Gbar$ & $\langle g_{pp}\rangle_{\Delta}$ & $P_{100}$ & $E_{\rm exf}$\\
 & & (eV) & & (eV\,\AA) & (eV) & (eV) & (eV\,\AA) & (eV) & (eV\,\AA) & & & (\AA$^2$) & & (meV/\AA$^2$)\\
\midrule
\ce{KCdAs} & $x$ & 0.162 & 0.14 & 0.18 & 0.18 & 0.162 & 0.68 & 0.170 & 1.26 & 0.004 & 35.7 & 72.39 & 0.00 & 24.6\\
\ce{TiNCl} & $x$ & 1.130 & 0.012 & 0.024 & 0.50 & 1.130 & 0.48 & 1.139 & 2.06 & 0.010 & 36.0 & 14.22 & 0.99 & 11.0\\
\ce{La2GeI2} & $x$ & 0.689 & $1.3\times10^{-3}$ & $6.3\times10^{-3}$ & 0.29 & 0.689 & 0.28 & 0.704 & 5.14 & 0.070 & 234.7 & 10.54 & 0.00 & 11.0\\
\ce{PbTe} & $x$ & 1.759 & 0.36 & 0.74 & 0.52 & 1.759 & 0.27 & 1.952 & 1.62 & 0.007 & 39.6 & 6.90 & 0.00 & 27.5\\
\ce{Tl2O} & $x$ & 1.179 & $2.0\times10^{-5}$ & $3.9\times10^{-5}$ & 0.46 & 1.185 & 0.27 & 1.206 & 3.23 & 0.037 & 217.2 & 8.40 & 0.00 & 19.4\\
\ce{ZrNCl} & $x$ & 2.439 & $1.2\times10^{-6}$ & $1.4\times10^{-6}$ & 0.77 & 2.440 & 0.19 & 2.455 & 1.18 & 0.017 & 30.7 & 2.59 & 1.00 & 9.7\\
\ce{HfBrN} & $x$ & 2.174 & $6.0\times10^{-4}$ & $5.8\times10^{-4}$ & 0.73 & 2.176 & 0.18 & 2.187 & 0.97 & 0.015 & 29.1 & 2.27 & 0.98 & 10.7\\
\ce{MoS2} & $x$ & 1.933 & $1.8\times10^{-9}$ & $2.7\times10^{-9}$ & 0.53 & 1.945 & 0.13 & 2.091 & 0.87 & 0.020 & 62.3 & 2.46 & 0.00 & 21.6\\
\ce{CdIBr} & $x$ & 3.631 & $1.6\times10^{-4}$ & $1.2\times10^{-4}$ & 1.05 & 3.650 & 0.049 & 4.111 & 0.25 & 0.017 & 11.3 & 0.41 & 0.00 & 10.7\\
\ce{HgI2} & $x$ & 2.562 & $1.5\times10^{-9}$ & $1.1\times10^{-9}$ & 1.28 & 2.628 & 0.048 & 2.628 & 0.87 & 0.025 & 25.7 & 0.86 & 0.00 & 11.5\\
\ce{IrI3} & $x$ & 1.579 & 0.46 & 0.14 & 1.43 & 1.579 & 0.034 & 2.322 & 0.31 & 0.929 & 66.1 & 0.064 & 0.02 & 13.4\\
\ce{MgCl2} & $x$ & 7.567 & $1.1\times10^{-6}$ & $1.2\times10^{-6}$ & 1.83 & 7.583 & 0.026 & 7.765 & 0.88 & 0.034 & 40.8 & 0.27 & 0.01 & 12.3\\
\ce{Mg(AlSe2)2} & $x$ & 2.176 & $6.0\times10^{-3}$ & $6.7\times10^{-4}$ & 0.49 & 2.176 & 0.025 & 2.177 & 0.10 & 0.011 & 4.7 & 0.52 & 0.00 & 14.4\\
\ce{KPt2Se3} & $x$ & 1.554 & $4.0\times10^{-8}$ & $5.8\times10^{-8}$ & 0.63 & 1.586 & 0.010 & 1.815 & 1.50 & 0.086 & 40.2 & 0.53 & 0.00 & 27.1\\
\ce{CuBr} & $x$ & 1.891 & $6.2\times10^{-3}$ & $4.7\times10^{-3}$ & 1.45 & 1.891 & $5.2\times10^{-3}$ & 1.964 & 0.49 & 0.034 & 16.1 & 0.41 & 0.00 & 15.5\\
\ce{InTeI} & $x$ & 2.969 & $3.7\times10^{-4}$ & $2.1\times10^{-4}$ & 0.84 & 3.096 & $1.7\times10^{-3}$ & 3.287 & 0.55 & 0.063 & 50.3 & 0.83 & 0.43 & 12.8\\
\ce{InSiTe3} & $x$ & 1.428 & $6.7\times10^{-8}$ & $2.9\times10^{-8}$ & 0.56 & 1.473 & $1.5\times10^{-3}$ & 1.509 & 0.12 & 0.101 & 17.1 & 0.27 & 0.01 & 18.5\\
\ce{Ta3SeI7} & $x$ & 0.373 & $2.9\times10^{-4}$ & $1.2\times10^{-4}$ & 1.25 & 0.382 & $5.2\times10^{-4}$ & 1.534 & 0.20 & 0.660 & 108.4 & 0.29 & 0.04 & 18.2\\
\ce{ScAg(PSe3)2} & $x$ & 2.228 & $5.5\times10^{-8}$ & $2.5\times10^{-8}$ & 0.86 & 2.248 & $1.9\times10^{-4}$ & 2.459 & 0.47 & 0.372 & 82.9 & 0.17 & 0.00 & 17.0\\
\ce{TiNCl} & $y$ & 1.130 & $3.0\times10^{-5}$ & $4.6\times10^{-5}$ & 0.50 & 1.565 & $1.5\times10^{-4}$ & 1.565 & 0.20 & 0.010 & 36.0 & 0.046 & 0.99 & 11.0\\
\ce{TeRhCl} & $x$ & 1.239 & $9.6\times10^{-4}$ & $2.1\times10^{-4}$ & 0.90 & 1.361 & $1.2\times10^{-4}$ & 1.452 & 0.22 & 0.039 & 0.7 & $5.1\times10^{-4}$ & 0.98 & 19.2\\
\ce{NbI2O} & $x$ & 1.383 & $1.3\times10^{-5}$ & $9.6\times10^{-7}$ & 0.98 & 1.529 & $1.1\times10^{-4}$ & 1.529 & 0.07 & 0.024 & 5.0 & $4.6\times10^{-3}$ & 0.98 & 13.6\\
\ce{Nb3SBr7} & $x$ & 0.427 & $1.2\times10^{-5}$ & $7.4\times10^{-6}$ & 1.68 & 1.045 & $5.3\times10^{-5}$ & 1.146 & 0.35 & 0.564 & 121.2 & 0.34 & 0.02 & 16.3\\
\ce{TeRhCl} & $y$ & 1.239 & $3.9\times10^{-7}$ & $4.5\times10^{-8}$ & 0.90 & 1.369 & $2.7\times10^{-5}$ & 1.693 & 0.11 & 0.039 & 0.7 & 0.041 & 0.98 & 19.2\\
\ce{LaIO} & $x$ & 6.631 & $1.2\times10^{-9}$ & $1.6\times10^{-10}$ & 0.85 & 6.907 & $1.3\times10^{-6}$ & 6.907 & 0.20 & 0.028 & $4.4\times10^{-3}$ & $7.0\times10^{-5}$ & 0.08 & 14.8\\
\bottomrule
\end{tabular}}
\end{table}

\subsection{Pseudopotential dependence}
\label{sec:bse-pseudo}

Two properties of the pseudopotentials change the $G_0W_0$ energies.
The first is the non-linear core correction. Yambo builds $V_{xc}$ from the valence density alone unless the pseudo-core charge is added on purpose, whereas Quantum ESPRESSO always includes it. The PseudoDojo pseudopotentials carry a core correction, the SG15 set does not. Including the core charge changes the direct quasiparticle gap by $-0.12$~eV for \ce{CdIBr}, $+0.10$~eV for \ce{CuBr}, $+0.22$~eV for \ce{HfBrN}, and $+0.05$~eV for \ce{Nb3SBr7}, and the excitons follow the gap almost rigidly (binding energies within 0.04~eV). All calculations with PseudoDojo include the core charge.

The second is the semicore. The exchange self-energy at an anion-$p$ valence-band maximum depends on whether the shallow $d$ shell of the anion is in the valence: the PseudoDojo-standard Br and I pseudopotentials freeze the $3d$ and $4d$ shells (7 valence electrons), the SG15 and the PseudoDojo-stringent ones keep them (17 electrons). For \ce{CdIBr} the stringent set raises the direct $G_0W_0$ gap from 4.04 to 4.68~eV at an unchanged DFT gap, mainly through the exchange self-energy at the valence-band maximum;
the lowest exciton moves from 3.06 to 3.63~eV and its binding energy from 0.98 to 1.05~eV.
For \ce{InTeI}, see \ref{sec:intei-pseudo}.

The Br $3d$ shell matters much less. Relative to the standard one, the stringent one moves the $G_0W_0$ gap of \ce{Nb3SBr7} from 2.19 to 2.10~eV with a rigid shift of its spectrum.
The largest change comes from the Hf $4f$ shell, which the stringent Hf pseudopotential keeps in the valence (26 instead of 12 electrons) and which lies 10--12~eV below the valence-band maximum of \ce{HfBrN}: the direct gap at $\Gamma$ falls from 3.91 to 2.90~eV.
Despite the change in the quasiparticle band gaps due to the pseudopotential, the exciton states shift collectively with the gap, so the relative positions of the excitons remain, and
the binding energy and $\langle W\rangle_{300\,\mathrm K}$ change little.

\subsection{\ce{InTeI} with three pseudopotential sets}
\label{sec:intei-pseudo}

\begin{figure}[htbp]
  \centering
  \includegraphics[width=0.85\linewidth]{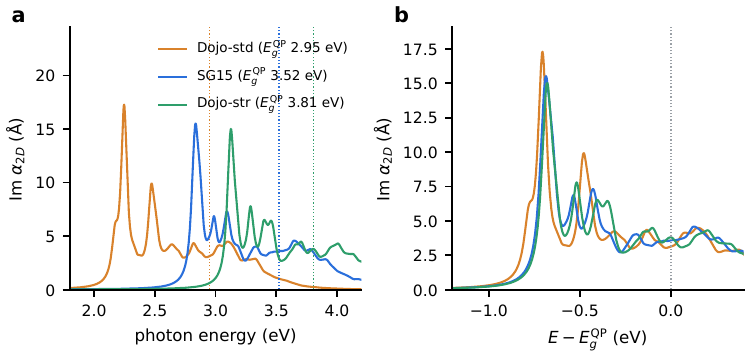}
  \caption{$GW$-BSE spectra of \ce{InTeI} with three pseudopotential sets. The sets are PseudoDojo standard (orange), SG15 (blue), and PseudoDojo stringent (green). \textbf{a} $\operatorname{Im}\alpha_{2D}(E)$ of Supplementary Equation~\eqref{eq:bse-weight} against photon energy; dotted lines mark the quasiparticle direct gaps. \textbf{b} The same spectra against the energy relative to each quasiparticle gap. Lorentzian width 30~meV, in-plane field along $x$.}
  \label{fig:intei-pseudo}
\end{figure}

\ce{InTeI} shows how strongly the $G_0W_0$ gap depends on which semicore shells the pseudopotential keeps in the valence.
We compute \ce{InTeI} with all three fully relativistic pseudopotential sets on the same structure and settings: PseudoDojo standard (I with 7 valence electrons), SG15 (I with 17), and PseudoDojo stringent (I with 17 and the In and Te $4s4p$ shells in the valence as well).
The settings are a $9\times9\times1$ mesh and an 8+8-band BSE window (Supplementary Fig.~\ref{fig:intei-pseudo}).
The three DFT direct gaps agree within 7~meV, but the quasiparticle gaps are 2.95, 3.52, and 3.81~eV. The difference comes from the exchange part of the self-energy, which shifts the valence and conduction states by different amounts when the semicore shells are added.

The spectrum moves almost rigidly with the gap. As shown in Supplementary Fig.~\ref{fig:intei-pseudo}b, the lowest exciton is bound by 0.83--0.86~eV, the main peak of $\operatorname{Im}\alpha_{2D}$ lies 0.68--0.71~eV below the gap with a height of 15--17~\AA, and the total weight of the bound excitons is 4.4--4.6~eV\,\AA.
The first bright exciton moves from 2.17~eV (572~nm) with the standard pseudopotential to 3.10~eV (400~nm) with the stringent one.
A frozen semicore shell therefore can bias the absolute energies, whereas binding energies, integrated weights, and the brightness ranking are stable against it.

\subsection{Fraction of the bound reached by the BSE excitons}
\label{sec:bse-bound}

For all 25 spectra we rebuilt the BSE Hamiltonian $H={\rm diag}(E_t)+K$ from the resonant kernel, the transition energies, and the dipoles stored by each calculation, and diagonalized it for all states below the quasiparticle gap. For \ce{KCdAs}, whose selected run includes the coupling block, we use the Tamm--Dancoff run with the same quasiparticle energies, mesh, and band window. The rebuilt exciton energies agree with those of Yambo within 0.6~meV. The rebuilt residuals of every level above 1\% of the brightest one agree with those of Yambo up to one common factor per run, with a scatter of at most 1.5\%.

\begin{figure}[htbp]
  \centering
  \includegraphics[width=\linewidth]{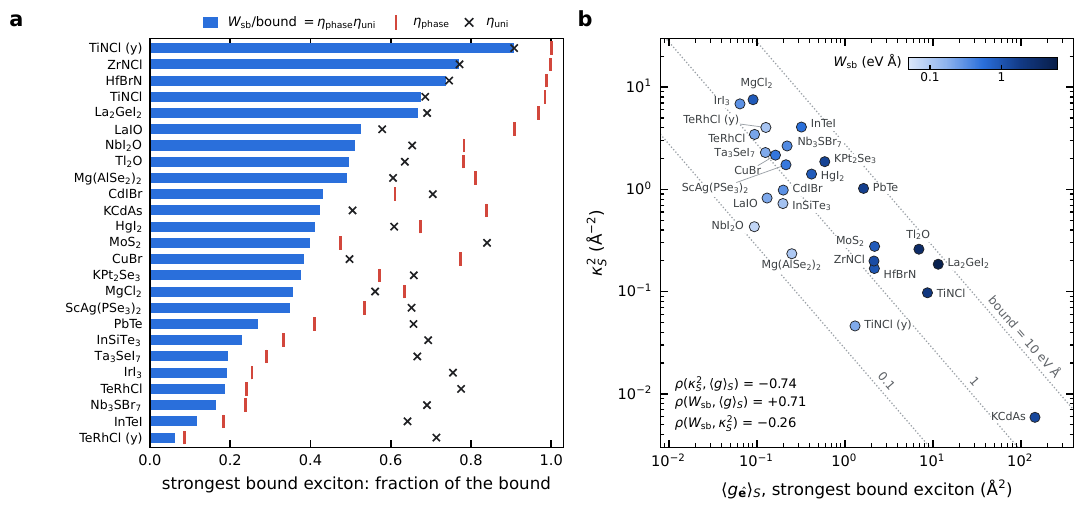}
  \caption{Fraction of the bound reached by the strongest bound excitons. The exciton eigenvectors are rebuilt from the stored BSE kernels of the 25 spectra.
  \textbf{a} Fraction of the bound of Supplementary Equation~\eqref{eq:bound} reached by the strongest bound exciton of each spectrum (bars) and its two factors, the phase alignment $\eta_{\rm phase}$ and the uniformity $\eta_{\rm uni}$ of the metric under the envelope.
  \textbf{b} The two factors of the bound for the same excitons, $\kappa_S^2$ against $\langle g_{\hat{\mathbf e}}\rangle_S$. The color gives $W_{\rm sb}$, the dotted lines mark constant values of the bound $(e^2/4)\,\kappa_S^2\langle g_{\hat{\mathbf e}}\rangle_S$, and $\rho$ is the Spearman coefficient of each pair.}
  \label{fig:bse-bound-eig}
\end{figure}

Supplementary Equation~\eqref{eq:bound} holds for any normalized eigenvector, and all 5107 levels below the gap satisfy it. How close a level comes to its bound is decided by the phase alignment (Supplementary Fig.~\ref{fig:bse-bound-eig}a). Among the strongest bound excitons of the 25 spectra the uniformity factor $\eta_{\rm uni}$ varies little, from 0.50 to 0.91, and is uncorrelated with the fraction of the bound ($\rho=0.03$), whereas the phase alignment $\eta_{\rm phase}$ varies from 0.09 to 1.0, which correlates strongly with the fraction of the bound ($\rho=0.97$). A flat edge spreads the exciton over 210--2000 transitions, against 10--30 for a dispersive edge, and their dipoles do not add up in phase, so the fraction of the bound reached decreases with the JDOS ($\rho=-0.63$).

The two factors of the bound vary by similar amounts among the strongest bound excitons, $\kappa_S^2$ over 3.1 decades and $\langle g_{\hat{\mathbf e}}\rangle_S$ over 3.4, and they are anticorrelated ($\rho=-0.74$; Supplementary Fig.~\ref{fig:bse-bound-eig}b). The flat edges host excitons that are localized in real space, with a large $\kappa_S^2$ and a small metric, so the bound spans only 1.7 decades and $W_{\rm sb}$ 1.8. $W_{\rm sb}$ increases with $\langle g_{\hat{\mathbf e}}\rangle_S$ ($\rho=0.71$) and has no significant correlation with $\kappa_S^2$ ($\rho=-0.26$, $p=0.22$). The metric therefore sets the ranking of $W_{\rm sb}$, and $\kappa_S^2$ narrows its range.

\subsection{Polarization contrast of the band edge}
\label{sec:bse-polarization}
\label{sec:polarization}
The polarization contrast $P_\Delta$ measures how strongly the independent-particle absorption at the band edge depends on the in-plane direction of the field.
It is listed for $\Delta=100$~meV, as $P_{100}$, in Supplementary Tables~\ref{tab:all49} and~\ref{tab:bse-results} and is obtained from the symmetric in-plane conductance tensor, integrated over the edge window of width $\Delta$ above the minimum direct gap, in the Cartesian frame with $\hat x\parallel\mathbf a_1$.
Its eigenvalues $\lambda_+\geq\lambda_-$ give $P_\Delta=(\lambda_+-\lambda_-)/(\lambda_++\lambda_-)$, which is 0 for isotropic absorption and 1 when only one in-plane axis absorbs.
$P_\Delta$ describes one fixed polarization for the whole window.
The window-averaged tensors of all 55 materials are part of the data release\cite{SI:LiuMarzari2026MCA}.

\ce{TiNCl} of the \ce{FeOCl} prototype absorbs almost exclusively along one in-plane axis in the 0.10-eV edge window (polarization contrast $P_{100}=0.99$, Supplementary Table~\ref{tab:all49}).
The bright axis is $x$ and the BSE agrees: the strongest bound exciton carries ten times more weight along $x$ than along $y$, and the thermally accessible weight differs by a factor of $3\times10^3$ between the two directions (Supplementary Table~\ref{tab:bse-results}).
For \ce{ZrNCl} and \ce{HfBrN} of the same prototype, the $y$-polarized $\langle W\rangle_{300\,\mathrm K}$ is 0.2\% and 1.8\% of the $x$-polarized value, in line with $P_{100}=1.00$ and 0.98. These two $y$-polarized weights come from the eigenvectors of \ref{sec:bse-bound} with the $y$ components of the dipoles, since the BSE Hamiltonian at $\mathbf q\to0$ does not depend on the field direction.

\end{document}